\documentclass[preprint,10pt]{elsarticle}
\usepackage[a4paper,margin=2.5cm]{geometry}
\usepackage[T1]{fontenc}
\usepackage{lmodern}
\usepackage{amsmath,amssymb,bm}
\usepackage{booktabs,array,multirow,makecell}
\usepackage{xcolor}
\definecolor{addedcolor}{RGB}{0,72,186}

\usepackage{enumitem}
\usepackage{placeins}
\usepackage{xspace}
\usepackage{hyperref}
\usepackage{orcidlink}
\biboptions{sort&compress}
\newcolumntype{P}[1]{>{\raggedright\arraybackslash}p{#1}}
\hypersetup{colorlinks=true,linkcolor=blue!50!black,citecolor=blue!50!black,urlcolor=blue!50!black}
\makeatletter

\renewcommand\subsection{\secdef{\fc@asubsection}{\fc@bsubsection}}
\def\fc@asubsection[#1]#2{\fc@subsection[#1]{#2:}}
\def\fc@bsubsection#1{\fc@subsection*{#1:}}
\newcommand\fc@subsection{\@startsection{subsection}{2}{\z@}{12\p@ \@plus 6\p@ \@minus 3\p@}{-6\p@}%
  {\normalfont\normalsize\itshape}}
\makeatother
\journal{Journal of Computational Physics}

\newcommand{\bnb}{\ensuremath{\langle|B_n|\rangle/\langle|B|\rangle}}

\newcommand{\XCoil}{XCoil\xspace}
\newcommand{\T}{^{\mathsf T}}
\setlist{itemsep=1pt}
\newcommand{\R}{\mathbb{R}}
\begin{document}

\begin{frontmatter}

\title{XCoil: Stellarator coil optimization with thousand-fold speedups}

\author[uw]{Pedro F.~Gil\,\orcidlink{0009-0000-1480-186X}\corref{cor1}}
\ead{pfgil@uw.edu}
\author[uw]{Alan A.~Kaptanoglu\,\orcidlink{0000-0002-6337-2907}}
\cortext[cor1]{Corresponding author}
\affiliation[uw]{organization={Department of Aeronautics and Astronautics, University of Washington},
  city={Seattle}, postcode={98195}, state={WA}, country={United States of America}}

\begin{abstract}
The design of stellarator coils can decide whether a stellarator can be built at all. Coils are traditionally designed after the plasma shape has
been optimized. Databases now contain hundreds of thousands of optimized
plasma shapes, but this coil-design step has remained a bottleneck.
To address it, we present \XCoil, a
coil optimization code for graphics and tensor processing units that enforces hard constraints, needs no tuning from one configuration to the next, and directly prevents coil interlinking. A single optimization at fixed weights takes tens of milliseconds, about a thousand times faster than existing
codes on comparable hardware. 
We present the detailed methodology, including the rescaling of the optimization variables, preconditioning and an extension to fast stochastic optimization.
We then use XCoil to generate a coil database several times larger than
existing $-$ 2.04 million coil sets for 193{,}348 stellarators of the QUASR and ConStellaration databases.
A simple machine learning model trained on these designs predicts coils from a given
plasma shape another two orders of magnitude faster, which allowed the generation of a new database of 128 million coil sets for 25.7 million new vacuum stellarators.
\end{abstract}

\begin{highlights}
\item XCoil: a Gauss-Newton augmented-Lagrangian coil design solver for GPUs and TPUs
\item A fixed-weight coil optimization takes tens of milliseconds, a thousand-fold speedup
\item Hard limits without tuned penalty weights, and a linking test on every step
\item Mode-weighted damping lowers the field error and halves the time of a direct solve
\item 2.04 million solved and 128 million predicted coil sets for vacuum stellarators
\end{highlights}


\end{frontmatter}

%======================================================================================================
\section{Introduction}\label{sec:intro}
A stellarator~\cite{spitzer1958} confines a fusion plasma in a three-dimensional magnetic field produced entirely by the
shape of its external coils. The field lines twist around the torus, and this twist keeps the charged particles from drifting out. A tokamak obtains most of the twist from a large current driven in the plasma, which has to be sustained
and can end abruptly in a disruption. A stellarator needs no such current and can operate in steady
state~\cite{helander2014theory}. A generic three-dimensional field, however, confines particles poorly, mainly through neoclassical transport~\cite{helander2014theory}, so the shape of a stellarator has to be carefully optimized.
Wendelstein~7-X (W7-X) has shown that such optimization works in practice~\cite{beidler2021w7x}.

Stellarators are usually designed in two stages~\cite{nuhrenberg1988qh}. The first stage optimizes the plasma boundary
for confinement and stability with codes such as VMEC~\cite{hirshman1983vmec},
DESC~\cite{dudt2020desc,panici2023desc1,conlin2023desc2,dudt2023desc3} and SIMSOPT~\cite{landreman2021simsopt}. Common targets are quasisymmetry and quasi-isodynamicity, two forms of omnigeneity, a property of the field strength
under which particles are confined much as in an axisymmetric
device~\cite{nuhrenberg1988qh,landreman2022precise,goodman2023qi,helander2014theory}. The second stage looks for coils whose field has no component normal to the target boundary, so that the boundary becomes a magnetic surface of their
vacuum field, but the coils must also respect engineering limits. They cannot be too long or too sharply bent to be wound, and they must stay far enough from each other and from the plasma to leave room for supports, the breeding blanket
and the neutron shield. Such limits often decide whether a design can be built. The fabrication of the non-planar coils
of W7-X was among the main challenges of its construction~\cite{bosch2013w7x}, and NCSX was cancelled after its cost
grew, largely because of the complex geometry and tight tolerances of its components~\cite{neilson2010ncsx}.
Single-stage methods optimize the plasma and the coils together~\cite{henneberg_single_stage,giuliani2022singlestage,jorge2023singlestage,Jorge_2024,smiet_single_stage,gil2026stochastic,Yu2024pm,Yu2026qss,fu2025quadcoil,fu2025coilproxy,gil2026qss}, but
the two-stage approach remains the most common.

Large databases now explore the design space systematically, with for example
QUASR~\cite{giuliani2024direct,giuliani2024comprehensive,quasr_zenodo} that contains hundreds of thousands of quasisymmetric
configurations, each with one coil set optimized together with it. Moreover, ConStellaration~\cite{cadena2025constellaration}
contains quasi-isodynamic boundaries without coils, and CoilStellaration~\cite{ewers2026coilstellaration} has added coil
sets for part of ConStellaration. Such databases show which regions of the design
space are attractive only if every configuration receives coils under the same engineering limits. Which configurations
admit such coils, and what makes their coils hard to find? Answering these types of questions
requires millions of coil optimizations. In this paper we build the solver and use it to build a large database so that the
companion paper~\cite{gil2026letter} can answer these questions.

Generally, stage-two codes fall into two families: winding surface methods and filament methods. Winding-surface methods represent the coils as a sheet of current on a
surface enclosing the plasma. NESCOIL~\cite{merkel1987} fits this current by least squares,
REGCOIL~\cite{landreman2017regcoil} adds a regularization, and QUADCOIL~\cite{fu2025quadcoil} admits quadratic objectives
and constraints and seeks global optima through a convex relaxation. These methods are fast and need no initial guess,
but the winding surface is fixed in advance and the discrete coils are cut from the current sheet afterwards, so the limits of the
final coils are controlled only indirectly. Filament methods instead optimize closed curves directly.
COILOPT~\cite{strickler2002coilopt} confined them to a winding surface, and FOCUS~\cite{zhu2018focus} relaxed this condition to 3D space. The approach has since been extended to coils of finite thickness in
FOCUSADD~\cite{mcgreivy2021focusadd} and, in SIMSOPT~\cite{landreman2021simsopt}, to precise quasisymmetry~\cite{wechsung2022precise}, coil errors~\cite{wechsung2022stochastic},
forces~\cite{hurwitz2025forces} and strain~\cite{huslage2025strain}, while DESC~\cite{conlin2024constraints} offers
constrained and least-squares formulations. As these problems are usually posed, however, they have three weaknesses. First, the field
error and penalties on the constraints are summed with weights tuned for each configuration, so the constraints hold only
approximately. Second, only a penalty prevents coils from passing through each other and interlinking. Third, a solve
with the limited-memory Broyden-Fletcher-Goldfarb-Shanno method~\cite{liu1989lbfgs,byrd1995lbfgsb} (L-BFGS) on a CPU takes tens of seconds to minutes, which is acceptable for one device but not for a database.

In this paper, we present \XCoil as a filament code built for large number of solves. It writes the field error as a sum of squares and imposes every
engineering limit as a hard constraint through an augmented Lagrangian, whose multipliers are updated automatically instead of being tuned by hand. Each subproblem is solved by a damped Gauss-Newton method on a GPU or TPU. Our main contributions are:
\begin{enumerate}[label=(\arabic*),leftmargin=*,nosep]
\item \textit{Speed.} A single optimization at fixed weights takes tens of milliseconds on one GPU, about a thousand times less than with existing codes, and a complete
solve that meets every limit takes about a second. Flux surfaces and Boozer coordinates of the coil field are also computed orders of
magnitude faster (Section~\ref{sec:speed}).
\item \textit{Hard limits and unlinked coils.} Every limit is a hard constraint, and any trial step that would link two
coils is rejected (Sections~\ref{sec:problem} and~\ref{sec:solver}).
\item \textit{Fourier continuation and Fourier damping.} Damping the high Fourier modes lowers the field error and halves the solve time, and should replace Fourier continuation (Section~\ref{sec:ladder}).
\item \textit{Stochastic coil optimization.} A linearization of the expected squared flux, exact up to terms of fourth order in the
coil error, makes a design robust to manufacturing errors at only a few times the cost of a deterministic one
(Section~\ref{sec:stoch}).
\item \textit{A coil database.} We designed 2.04 million coil sets for 193{,}348 vacuum stellarators of QUASR and ConStellaration and recorded
the flux surfaces, rotational transform and quasisymmetry of the vacuum field of each (Section~\ref{sec:quasr}).
\item \textit{Coil sets predicted from the boundary.} A simple machine learning model trained on the database predicts a coil set from a plasma shape another two orders of magnitude faster, and it has produced 128 million coil sets for new configurations
(Section~\ref{sec:hybrid}).
\end{enumerate}

%======================================================================================================
\section{Problem formulation}\label{sec:problem}

Although XCoil can be used to design finite-pressure stellarators, throughout this work the target is a vacuum stellarator, where the plasma pressure is taken to be zero, and the coils must reproduce its vacuum field. This is because the primary benchmarks and coil database generation are performed for existing vacuum stellarator databases. Every engineering requirement is written as a constraint with a threshold in physical units, while the objective contains only the field error and two small regularizers with fixed weights.

\subsection{Coils, symmetry and variables}\label{sec:coils}

Each of the $N_c$ base coils of a half field period is a closed curve $\bm\gamma_j(s)\in\R^3$, $s\in[0,1)$, $j=1,\dots,N_c$, whose
Cartesian components are Fourier series of order $p$,
\begin{equation}\label{eq:curve}
\bm\gamma_j(s)=X_j\,b(s),\qquad X_j\in\R^{3\times(2p+1)},\qquad
b(s)=(1,\ \sin2\pi s,\ \cos2\pi s,\ \dots,\ \sin2\pi ps,\ \cos2\pi ps)\T,
\end{equation}
with $p=12$ in the database. 
% We use the same coefficients as SIMSOPT~\cite{landreman2021simsopt}, so coil sets such as QUASR's can be
% exchanged between the two codes without refitting. The curves are closed and smooth by construction and their curvature and torsion follow analytically, while the order $p$ alone sets the resolution, which the solver uses in Section~\ref{sec:ladder}.
The other coils follow from the base coils by toroidal
rotations and stellarator symmetry~\cite{dewar1998symmetry}. The design vector is
\begin{equation}\label{eq:x}
x=(\mathrm{vec}\,X_1,\ \dots,\ \mathrm{vec}\,X_{N_c},\ u)\in\R^n,\qquad n=3N_c(2p+1)+N_c-1,
\end{equation}
where $u\in\R^{N_c-1}$ holds the free currents. The sum of the base-coil currents is held fixed. Each coil carries current $I_j = I_0(1+\epsilon_j)$, where $\epsilon_j = u_j$ for $j < N_c$ and $\epsilon_{N_c} = -\sum_{j < N_c} u_j$. Thus, the total current is always $\sum_j I_j = N_c I_0$. Fixing the sum fixes the net poloidal current that links the plasma, and with it the
toroidal field, since otherwise the solver could lower the normal field simply by shrinking every current. The value
of $I_0$ only sets the strength of the field and does not affect the normalized objective of Section~\ref{sec:objective}. Each curve is sampled at $K$ uniformly spaced points, with index $k=1,\dots,K$. Finally, all configurations are scaled to the ARIES-CS power plant~\cite{najmabadi2008aries}, with a minor radius of 1.70\,m and 5.7\,T on the magnetic axis, so that
one set of limits in metres means the same for every configuration.

\subsection{Objective}\label{sec:objective}

The objective is the normalized squared flux of filamentary coil optimization~\cite{zhu2018focus,wechsung2022precise}.
A vacuum field that has a given toroidal net flux and is tangent to a toroidal surface is fully determined inside this surface~\cite{merkel1987}, so coils that produce no normal field on the target boundary reproduce the target field everywhere in its volume. \XCoil writes this objective as a sum of squared residuals, one per boundary point, rather than as a single number, and this lets the Gauss-Newton model of Section~\ref{sec:solver} capture its curvature from first derivatives only. The Biot-Savart field $\bm B$ is evaluated at $N_q$ points $\bm x_q$ of one half period of the boundary, which by
stellarator symmetry gives the full-torus integral exactly. With unit normals $\bm n_q$ and area weights $w_q$ that sum to $W$, the flux residuals and the normalized squared flux $f_B$ are
\begin{equation}\label{eq:fB}
r_{B,q}=\sqrt{\frac{10^4\,w_q}{W}}\,\frac{(\bm B\cdot\bm n)_q}{B_{\mathrm{ref}}},\qquad
f_B=\|r_B\|^2=\frac{10^4}{W\,B_{\mathrm{ref}}^2}\sum_{q=1}^{N_q}w_q\,(\bm B\cdot\bm n)_q^2.
\end{equation}
The reference field strength $B_{\mathrm{ref}}$ only makes the residuals dimensionless. It is the root mean square of $|\bm B|$ on the boundary for the starting coils and is held fixed during the solve, so that it does not enter the derivatives. This is sufficient because the fixed sum of the currents already sets the strength of the field (Appendix~\ref{app:settings}). Two regularizers complete the
residual vector $r=(r_B,r_{\mathrm{gauge}},r_{\mathrm{arc}})\in\R^{N_r}$ with
\begin{equation}\label{eq:F}
F(x)=\|r(x)\|^2=f_B+w_{\mathrm{gauge}}R_{\mathrm{gauge}}+w_{\mathrm{arc}}R_{\mathrm{arc}}.
\end{equation}
Both regularizers act only on how the curves are parametrized. $R_{\mathrm{gauge}}$ penalizes variations of the speed $\|\bm\gamma_j'(s)\|$ along each coil, which keeps the sample points evenly spaced and removes the flat directions that a reparametrization would otherwise create, and $R_{\mathrm{arc}}$, as in SIMSOPT~\cite{landreman2021simsopt}, penalizes the variance of the incremental arclength above a
threshold. Since neither term changes the field or any limit, they do not compete with the field error, and their weights are fixed (Appendix~\ref{app:settings}) rather than adapted by the augmented Lagrangian of
Section~\ref{sec:al}.

\subsection{Constraints}\label{sec:constraints} Every solve imposes the five limits that are
standard in filamentary optimization~\cite{wechsung2022precise,landreman2021simsopt}, written as $N_g$ dimensionless rows $g(x)\le0$. With $j$ the index of a base coil and $k$ the index of a sample point along it, the rows are
\begin{equation}\label{eq:g}
g=\begin{bmatrix}
(L-L_{\max})/L_{\max}\\
\bigl(\kappa_{jk}-(1-\xi)\kappa_{\max}\bigr)/\kappa_{\max}\\
\bigl(\mathrm{MSC}_j-(1-\xi)\mathrm{MSC}_{\max}\bigr)/\mathrm{MSC}_{\max}\\
\bigl((1+\xi_d)d_{cc,\min}-d_{cc,jk}\bigr)/d_{cc,\min}\\
\bigl((1+\xi_d)d_{cs,\min}-d_{cs,jk}\bigr)/d_{cs,\min}
\end{bmatrix}
\begin{matrix}\in\R^{1}\\\in\R^{N_cK}\\\in\R^{N_c}\\\in\R^{N_cK}\\\in\R^{N_cK}\end{matrix},
\qquad N_g=1+3N_cK+N_c,
\end{equation}
where $L$ is the total length of the base coils, $\kappa_{jk}$ the curvature at point $k$ of coil $j$ and $\mathrm{MSC}_j$ the
mean squared curvature of coil $j$. The distance $d_{cc,jk}$ is the smallest distance from point $k$ of coil $j$ to any other coil of the device, and $d_{cs,jk}$ is its smallest distance to the plasma boundary. The thresholds are $L_{\max}$, $\kappa_{\max}$, $\mathrm{MSC}_{\max}$, $d_{cc,\min}$ and $d_{cs,\min}$. In the database the total length is replaced by one row per base coil,
$L_j\le L_{\max}$, so that no coil can grow at the expense of the others. The full list of constraints of \XCoil is given in Table~\ref{tab:constraints}.

The rows are written in a form that suits a Gauss-Newton solver. Since the minimum distance between two coils is not differentiable where the nearest point jumps from one place to another, both distances are evaluated as soft minima, $-\alpha^{-1}\log\sum_i\exp(-\alpha d_i)$, where the $d_i$ are the distances from point $k$ of coil $j$ to
every point of every other coil for $d_{cc,jk}$, and to a grid on the plasma boundary for $d_{cs,jk}$. The soft minimum is smooth and never larger than the true minimum~\cite{boyd2004convex}, which guarantees that a design keeping the smoothed limit also keeps the true one. Each limit on a largest value also enters as one row per coil point, whereas SIMSOPT integrates a penalty along the coil. In this way each row states the limit exactly and has its own multiplier, and the solver acts only on the few points that actually bind. Small margins $\xi$ and $\xi_d$ absorb the solver tolerance and rounding errors (Appendix~\ref{app:settings}), and the final evaluation checks the true limits.

Three more constraints are added for some of the database runs in this work, each with one row per base coil, with the goal of exploring the effects of additional coil regularization terms. The first bounds the torsion of coil $j$ through its curvature-weighted root mean square $\tau_j$, since the torsion itself is undefined where the
curvature vanishes. 
The second bounds the nonconvexity $\Upsilon_j$, the mean square of the curvature in the
coil's best-fit plane where it has the opposite sign to its mean. The third bounds a smooth maximum $\mathcal F_j$ of the Lorentz force per unit length, including the self-force of a conductor of
finite radius~\cite{hurwitz2024regularized,hurwitz2025forces}.

Linking cannot be a row, because the Gauss linking number~\cite{ricca2011linking} of two coils is an integer and has no useful
derivative. Added to the objective as a penalty~\cite{giuliani2024direct,wiedman2024qh}, it steers the optimizer only while it outweighs the other terms. \XCoil instead rejects every trial step that would link two coils, which, to our
knowledge, no earlier stellarator coil optimizer does. This can be suboptimal in certain cases, obtaining the best coil solution may require interlinking coils during the optimization, before the coils delink later. We consider this worth the risk, since empirically we still find very high-performance solutions, and barring an optimization failure or infeasibility, we essentially never produce a solution with interlinked coils.

\begin{table}[!htb]\centering\footnotesize
\caption{The constraints of \XCoil, the number of rows each contributes, with $K$ points per coil, and the reason why they are set as constraints.
The first five limits enter every solve, the next three enter scan~4 of the database, and the linking test applies to
every trial step.}\label{tab:constraints}
\setlength{\tabcolsep}{4pt}
\begin{tabular}{P{3.4cm}P{1.15cm}P{10.6cm}}\toprule
limit & rows & reason\\\midrule
coil length & $N_c$, or 1 & Sets the cost of the conductor and bounds the room for complex shapes. Without it, the
optimizer lowers the field error by lengthening the coils.\\
curvature & $N_cK$ & A conductor can only be bent down to a smallest radius, set by the strain the superconductor
tolerates and by the winding process.\\
mean squared curvature & $N_c$ & Bounds the bending of the whole coil, so that a coil cannot be wavy everywhere while
staying below the pointwise limit.\\
coil-coil distance & $N_cK$ & Leaves room between neighbouring coils for winding packs, casings and supports, and for
assembly.\\
coil-surface distance & $N_cK$ & Leaves room for the first wall, blanket and shield. Coils close to the plasma reproduce
its field more easily~\cite{kappel2024gradient}, so without this limit the optimizer would trade that room for
accuracy.\\
torsion $\tau_j$ & $N_c$ & Limits the twist of the conductor, which strains tape superconductors~\cite{huslage2025strain}.\\
nonconvexity $\Upsilon_j$ & $N_c$ & Prevents concave sections, which are hard to wind on a former and are pushed outwards by the magnetic
load, so that they would need extra support.\\
force per unit length $\mathcal F_j$ & $N_c$ & Bounds the Lorentz force, including the regularized
self-force~\cite{hurwitz2024regularized}, which sets the stress in the winding pack and the mass of the structure that holds
the coils~\cite{hurwitz2025forces}.\\
linking & step test & Linked coils cannot be built, and a coil that passes through another during a solve changes the
topology of the coil set even if the distances are restored later.\\\bottomrule
\end{tabular}
\end{table}

\subsection{The optimization problem}\label{sec:pgn}

Together, the objective and the constraints define the problem
\begin{equation}\label{eq:problem}
\min_{x\in\R^n}\ F(x)\quad\text{subject to}\quad g(x)\le0.
\end{equation}
The normal field is driven as low as the constraints allow, and the only inputs are the thresholds of the constraints, so the same
problem can be posed for every configuration of a database. Since the problem is nonconvex, a solve finds a local minimum that depends on its start.

\subsection{Evaluation}\label{sec:cert}

Every final design is re-evaluated independently of the solver, and it is \emph{within the limits} if it violates no
hard constraint by more than a small tolerance $v_{\mathrm{tol}}$, no coils are linked and the field evaluation converged. Its quality is measured by the \emph{field error}
\begin{equation}\label{eq:e}
e=\bnb,
\end{equation}
and it is \emph{high-performance} if $e<10^{-3}$. 
% For the database we also ask whether the coil field keeps the physics of the configuration inside the plasma. 
To check that a coil set reproduces the inner flux surfaces of the plasma, and not only its boundary, these surfaces have to be computed and the field transformed to Boozer coordinates. 
We extensively evaluate the final solutions in vacuum by computing quadrature flux-minimizing surfaces (QFMs)~\cite{dewar1994qfm,hudson1996almost} directly from the final coils, which well-approximate the final flux surfaces. 
\XCoil also computes both QFMs and the Boozer coordinates on the GPU, orders of magnitude faster than SIMSOPT and
booz\_xform~\cite{booz_xform} (Appendix~\ref{app:surfbench}), so the final flux surfaces, rotational transform and quasisymmetry of every design in the database can be computed.
This is another reason that we analyze primarily vacuum stellarators in this work, the difference between the fixed-boundary plasma and the final self-consistent design from the coils can be explicitly measured and very rapidly computed.

From these final metrics, we say that a design is \emph{feasible} if no coils are linked, it satisfies both distance constraints, and the quasisymmetry of the final vacuum field is not much worse than that of QUASR's own coils for the same configuration. Here and below, a tilde marks a value computed from the field of the final coils. We measure quasisymmetry by the two-term quasisymmetry error~\cite{landreman2022precise} averaged over flux surfaces of the coil field, and a feasible design may have at most a hundred times the error of QUASR's coils, $\langle\tilde f_{\mathrm{QS}}\rangle\le100\,\langle f_{\mathrm{QS}}\rangle$ (Appendix~\ref{app:records}). For the quasi-isodynamic configurations of
Appendix~\ref{app:cst}, the quasi-isodynamic residual $\tilde r_{\mathrm{QI}}$ on the outermost flux surface takes the place of the quasisymmetry error.

%======================================================================================================
\section{Solver}\label{sec:solver}
We now describe in detail the important elements of building a very rapid but effective coil optimization solver, XCoil.  
The solver runs entirely on the accelerator, as JAX~\cite{jax2018github} programs compiled by XLA~\cite{xla}. Compiled programs need arrays of fixed size, and this guided several of the choices below.

\subsection{Augmented Lagrangian}\label{sec:al}
The coil optimization problem described above typically has $8-12$ objectives or constraints, each of which requires some weighting on its relative importance. Manual tuning is very costly and suboptimal for exploring such a high-dimensional space of possible weights. Therefore, we use classical augmented Lagrangian methods for automatically tuning the weights in the problem.

Moreover, the usual alternatives to an augmented Lagrangian fit this setting poorly. For example, a quadratic penalty, as used in SIMSOPT, meets a limit only as its weight grows without bound, so that the subproblems become ill conditioned~\cite[ch.~17]{nocedal2006}, while a barrier method needs a start that already satisfies every limit~\cite[ch.~19]{nocedal2006}. Moreover, active-set
methods such as sequential quadratic programming~\cite[ch.~18]{nocedal2006} solve linear systems whose size changes
with the set of active limits, which scales poorly on GPUs~\cite{montoison2025gpu} and clashes with fixed array sizes. We therefore
use the Powell-Hestenes-Rockafellar augmented Lagrangian for
inequalities~\cite{hestenes1969,powell1969,rockafellar1973,bertsekas1982} and~\cite[ch.~17]{nocedal2006}, which has recently
also been applied to stellarator coil and single-stage optimization~\cite{fu2025coilproxy,gil2026auglag, gil2026qss}. It shifts a
quadratic penalty on each row by an estimate of that row's Lagrange multiplier, with one penalty parameter $\chi>0$ and
multipliers $\lambda\in\R^{N_g}_{\ge0}$, as
\begin{equation}\label{eq:merit}
\Phi(x,\lambda,\chi)=\|r(x)\|^2+\frac{\chi}{2}\,\|h(x)\|^2,\qquad h=\bigl[g(x)+\lambda/\chi\bigr]_+.
\end{equation}
Each outer iteration approximately minimizes $\Phi$ over $x$ and then updates $\lambda$ and $\chi$. Because the multipliers
converge, the limits are met at a finite penalty and the subproblems stay well conditioned. Moreover, since $\Phi$ is again a sum of squares, every subproblem is an unconstrained least-squares problem.
Most importantly for a database, the multipliers are set by the measured violations rather than by the user, and weights are automatically tuned.

\subsection{Inner loop}\label{sec:inner}

Each subproblem is minimized by Levenberg-Marquardt steps on the Gauss-Newton model of $\Phi$. With
$J=\partial r/\partial x\in\R^{N_r\times n}$ and $A=\partial g/\partial x\in\R^{N_g\times n}$, the gradient and the model
Hessian are
\begin{equation}\label{eq:model}
\nabla\Phi=2J\T r+\chi A\T h,\qquad H=2J\T J+\chi A_a\T A_a+S_{\mathrm{arc}},
\end{equation}
where $A_a$ keeps only the rows with $g_i+\lambda_i/\chi>-\delta$, the active rows and those about to become active, and
$S_{\mathrm{arc}}$ is the Gauss-Newton term of the arclength penalty. Unlike the Newton method of
FOCUS~\cite{zhu2018newton}, this model needs no second derivatives of the Biot-Savart law. The terms it leaves out scale
with the field residuals, which are small at good designs. With about a thousand residuals the model also has high rank,
whereas L-BFGS builds a low-rank estimate from past gradients. Leaving out the inactive rows is exact, as they do not contribute to $\nabla\Phi$, and it saves most of the numerous coil-coil rows.

Keeping the rows that are about to become active, on the other hand, is essential, because the penalty term has a jump in its second derivative~\cite{rockafellar1973,bertsekas1982,birgin2014practical} , and the curvature that a row adds to $\Phi$ jumps from zero to
$\chi\,\nabla g_i\nabla g_i\T$ when the row becomes active. A model built from only the active rows therefore has no curvature for a row just short of its limit, so the step overshoots that limit and $\Phi$ rises. The step is then rejected or undone by the next one, and the iterates oscillate across the limit. Because many pointwise rows lie close to their limits near a solution, this would happen at almost every step. Including the rows within $\delta$ of becoming active shows the model every limit that the step is about to reach. Since these rows have $h_i=0$, they only add a positive semidefinite term to $H$ and make the predicted decrease conservative, which lets the damping stay small and the steps long. 
% The extra cost is small, because such rows are few.

The trial step solves the damped system
\begin{equation}\label{eq:step}
\bigl(H+\mu D\bigr)\,\Delta x=-\nabla\Phi,\qquad D=\mathrm{diag}\bigl((1+o_i)^2\bigr),
\end{equation}
by a Cholesky factorization~\cite{golub2013matrix}. Here $o_i$ is the order of the Fourier mode of Equation~\eqref{eq:curve} that variable $i$ multiplies, a dimensionless integer between 0 and $p$. It is zero for the constant
terms and for the currents, and the sine and cosine coefficients of one mode have the same order. For $\mu>0$ the factorization always exists, and $\mu$ acts as a trust-region radius in the norm of
$D$~\cite{more1978}. We call this choice of $D$ \emph{Fourier damping}. It is the same as a rescaling of the optimization variables, because Equation~\eqref{eq:step} is exactly the plain Levenberg step, with $D=I$, of the same problem written in the variables $y_i=(1+o_i)\,x_i$. Without damping, $\mu=0$, the matrix $D$ does not enter Equation~\eqref{eq:step}, and the Gauss-Newton step is the same in any scaled variables. The scaling therefore acts only through the damping, and the case without rescaling is the plain Levenberg damping $D=I$ with the same $\mu$. Written as a damping, the rescaling changes only the step and leaves $x$, the residuals and the constraints as they are. The choice of $D$ follows from the geometry of the coils, since the field of a short-wavelength ripple of a coil decays over about one wavelength and barely reaches the plasma, whereas the same ripple changes the curvature strongly. 
Weighting each mode by the square of its order penalizes a step for how much it bends a coil and not only for how far it moves it, so the high modes take the smallest steps. A related idea, exponential spectral
scaling~\cite{jang2026ess}, rescales the Fourier coefficients of
plasma boundaries by a factor that grows exponentially with the mode number.

Instead of a line search, the method relies on this damping to converge from distant starts, and a step is accepted if the gain ratio, the actual over the predicted decrease of $\Phi$,
\begin{equation}\label{eq:gain}
\eta=\frac{\Phi(x)-\Phi(x+\Delta x)}{-\nabla\Phi\T\Delta x-\tfrac12\Delta x\T H\Delta x}>\eta_{\mathrm{acc}},
\end{equation}
exceeds a threshold and no coil becomes linked with another, and $\mu$ is then updated by Nielsen's
rule~\cite{nielsen1999damping}. Raising $\mu$ both shortens the step and turns it towards steepest descent, which
helps where the Gauss-Newton direction is poor, and a rejected trial costs only one evaluation and one factorization.
The linking test computes the rounded Gauss linking numbers~\cite{ricca2011linking} of every base coil with every other coil.
Any step that changes one of them is rejected, and $\mu$ then rises until no coil passes through another. Jacobians are only
evaluated at accepted points and are reused for a few steps while the model predicts well (Appendix~\ref{app:settings}). Since
$\Phi$ itself is always evaluated exactly, an outdated model costs at most one rejected trial.

\subsection{Outer update and stopping}\label{sec:outer}

After every outer iteration the multipliers are updated as $\lambda\leftarrow[\lambda+\chi g]_+$, where the penalty $\chi$ is raised only if the inner loop converged but the violations did not fall enough, or if the inner loop stalled repeatedly,
in the spirit of LANCELOT and ALGENCAN~\cite{conn1992lancelot,birgin2014practical}, so $\chi$ stays as small as
the multipliers allow. The inner tolerance is tightened after each converged inner loop, so that the early subproblems, whose multipliers are still inaccurate, are solved only loosely (Appendix~\ref{app:settings}). 
One mismatch remains between the objective and the measure of quality. The evaluation of Section~\ref{sec:cert} measures the field error $e$, a ratio of mean absolute values of the normal field and of the field strength, whereas $f_B$ is a sum of squares. Under the same constraints the two have different minimizers, since the sum of squares is dominated by the boundary points with the largest normal field, and a solve that lowers $f_B$ does not always lower $e$. From the second outer iteration on, the flux residuals are therefore reweighted once per outer iteration by iteratively reweighted least squares~\cite{holland1977irls}. Each squared residual $r_{B,q}^2$ is multiplied by a weight proportional to $\sqrt{w_q}/|r_{B,q}|$, evaluated at the current coils and then held fixed. At these coils the weighted sum of squares is proportional to the area-weighted mean of $|\bm B\cdot\bm n|$, the numerator of $e$, so the solve approaches a minimizer of $e$ while every subproblem remains a least-squares problem (Appendix~\ref{app:settings}).
The solve ends when the hard limits are met to within $v_{\mathrm{tol}}$ and $F$ has stopped changing, so the field error keeps decreasing after the limits are met.

\subsection{Fourier continuation and damping}\label{sec:ladder}
There has been open questions about the right way to regularize the nonconvex problem. The view is that low-order Fourier modes should be prioritized, since at a low order the coils are cheaper to compute and have fewer ways to ripple, which leaves fewer poor local minima and lets the solve fix their position and overall shape first.
Fourier continuation solves the problem first at a low Fourier order, adds higher modes set to zero,
and repeats up to the final order~\cite{landreman2022precise,conlin2023desc2}. \XCoil follows the Fourier resolution ladder $4\to8\to 12$ and restarts the augmented Lagrangian at each order. Beyond order 12 we found diminishing returns. Since the added modes start at zero, each later order begins from the same curve and only refines it.

We tested what the continuation and the Fourier damping contribute by solving the coil problems of 12{,}000 configurations four times, with and without each
of them (Appendix~\ref{app:fourier}). Compared with a direct solve without rescaling, the Fourier damping usually  lowers the median field error on both quasisymmetric and quasi-isodynamic configurations, and makes the median solve roughly two times faster. The continuation lowers the field error by a similar amount but a solve with the continuation takes more than twice as long as the direct solve with Fourier damping. Fourier damping therefore produces most of the gain in less than half of the time, and it is the setting that we recommend, this supports the findings of previous results on exponential spectral scaling~\cite{jang2026ess}. The database here was built using both Fourier damping and Fourier continuation, with a final order of 12, we could have saved a factor of two in compute while sacrificing minimal performance.

%======================================================================================================
\section{Results}
\subsection{Speed}\label{sec:speed}

The cost of one coil optimization limits how many solves a study of many configurations can afford. In this section we show that \XCoil lowers this cost by three to four orders of magnitude compared with existing codes, with the speedups collected in Table~\ref{tab:speedup}.

We compare \XCoil with two established open-source codes, SIMSOPT and DESC~\cite{dudt2020desc,conlin2024constraints}, on three configurations, namely the quasi-axisymmetric and quasi-helical designs of Landreman and Paul~\cite{landreman2022precise}, which we
call LP-QA and LP-QH, and the standard configuration of W7-X~\cite{beidler1990w7x,klinger2017w7x,pedersen2016w7x}. The details of each stellarator and its coil optimization defaults are shown in Table~\ref{tab:devices} in Appendix~\ref{app:bench}. Every
code starts from the same coils, imposes the same limits and runs with its default settings for the same number of
iterations. SIMSOPT runs on CPUs and DESC on the same GPU as \XCoil. Because both use fixed weights, one of their solves corresponds to one inner loop of \XCoil. A complete \XCoil solve also
adjusts the multipliers until the limits hold, so we report both. Even a single evaluation of the objective is about ten times faster in \XCoil than in DESC on the same GPU, and about a hundred times faster than in SIMSOPT on a single CPU (Table~\ref{tab:speedup}). The gap narrows once derivatives are included, and since DESC runs on the same hardware, the remaining difference comes from the method, as it forms and factorizes a full Jacobian at every iteration,
whereas most trial steps of \XCoil are either rejected or reuse an earlier Jacobian.

\begin{figure}[!htb]\centering
\includegraphics{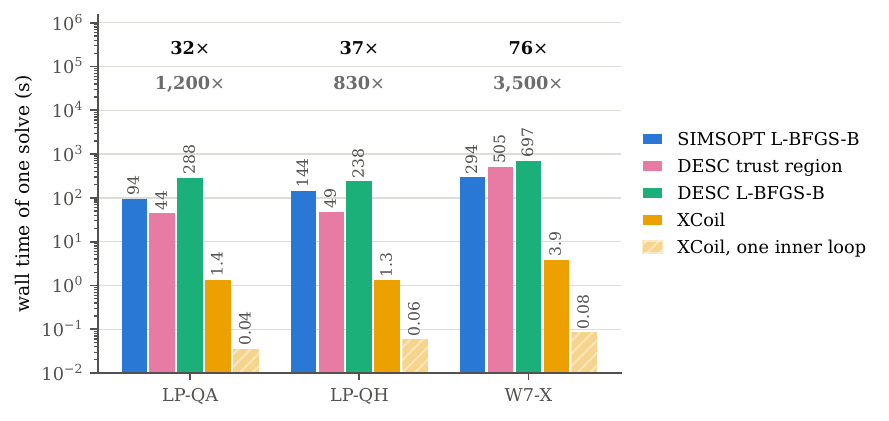}
\caption{Wall time of one solve of the three codes on the three configurations at the common iteration count
$N_{\mathrm{it}}$ of Appendix~\ref{app:codes}, and of one inner loop of \XCoil (hatched). The bold
numbers above each configuration give the speedup of \XCoil over the fastest of the other codes, for the complete
solve on top and for one inner loop below. 
% At $N$ the field errors of all solves lie between $6.4\times10^{-4}$ and
% $9.1\times10^{-3}$, and those of \XCoil between $6.8\times10^{-4}$ and $2.4\times10^{-3}$.
}
\label{fig:speed}
\end{figure}

Over a whole solve these savings add up (Figure~\ref{fig:speed}), as a single inner loop of \XCoil, which already
comes close to the final field error, runs three to four orders of magnitude faster than a solve of the other codes. Even
a complete solve, which satisfies every limit, is still one to two orders of magnitude faster. Since all three codes reach similar
field errors, these numbers compare speed and not accuracy. Batches of solves that share one GPU give speedups of the same order (Table~\ref{tab:speedup} and Appendix~\ref{app:codes}). At the speed of scan~1 of the database of Section~\ref{sec:quasr}, a million complete \XCoil solves take about a hundred hours on
one GPU, which made the database affordable.

\begin{table}[!htb]\centering\small
\caption{Speedups of \XCoil on the benchmark of Appendix~\ref{app:bench}. A fixed-weight
solve of SIMSOPT or DESC is compared with one inner loop of \XCoil, and the batches are normalized to 5{,}000 solves of 5{,}000 iterations each on one GPU.}\label{tab:speedup}
\begin{tabular}{llr}\toprule
quantity & compared with & speedup\\\midrule
objective evaluation & DESC, same GPU & $\sim10\times$\\
objective evaluation & SIMSOPT, one CPU & $\sim100\times$\\
evaluation with derivative & DESC and SIMSOPT & several to tens of times\\
fixed-weight solve & DESC and SIMSOPT & $800$-$8{,}000\times$\\
fixed-weight solve & fastest of DESC and SIMSOPT & $830$-$3{,}500\times$\\
complete solve, inside the limits & fixed-weight solves of DESC and SIMSOPT & $30$-$200\times$\\
complete solve, inside the limits & fastest fixed-weight solve of DESC and SIMSOPT & $32$-$76\times$\\
batch of solves & fastest batch of DESC and SIMSOPT & $18$-$32\times$\\
batch of inner loops & fastest batch of DESC and SIMSOPT & $1{,}200$-$1{,}500\times$\\
flux surface & SIMSOPT, one CPU & $10^2$-$10^4\times$\\
Boozer transform & booz\_xform, one CPU & $10$-$100\times$\\\bottomrule
\end{tabular}
\end{table}
%======================================================================================================
\subsection{Stochastic coil optimization}\label{sec:stoch}

Winding, assembly and electromagnetic loads displace the conductor of real coils by millimetres to centimetres, and the resulting field errors can open magnetic islands and degrade confinement. Stellarators are therefore built to tight tolerances, such as the positioning of the coils of W7-X to within millimetres~\cite{bosch2013w7x,pedersen2016w7x}, and such expensive tolerances also contributed to the cancellation of NCSX~\cite{neilson2010ncsx}. A design whose field degrades less when its coils are displaced would allow looser tolerances and cheaper coils.

Stochastic coil optimization~\cite{wechsung2022stochastic,gil2026stochastic} looks for such designs by minimizing the expected squared flux over random coil errors instead of the squared flux of the nominal coils, and with \XCoil it becomes nearly as cheap as a deterministic solve. We use the coil-error model of SIMSOPT~\cite{wechsung2022stochastic,landreman2021simsopt}, so that both codes solve the
same problem, where an error is a smooth random displacement $\bm\delta(s)$ of each coil. Its Cartesian components are
independent periodic Gaussian processes in $s$ with zero mean and covariance
\begin{equation}\label{eq:kernel}
k(s,t)=\sigma^2\sum_{i\in\mathbb Z}\exp\bigl(-(s-t+i)^2/\ell^2\bigr).
\end{equation}
Here $\sigma$ sets the size of each Cartesian component of the displacement and the correlation length $\ell$ how far along the coil it stays
similar. \emph{Systematic} errors are drawn once per base coil and repeated on
all its symmetric copies, as if every copy were wound on the same faulty former, whereas \emph{statistical} errors are drawn independently for every coil. Unless stated otherwise, $\sigma=1$\,cm and $\ell=0.5$, at which each component has the variance $1.04\,\sigma^2$, so that with both kinds of error the root-mean-square displacement of a coil point is about $2.5\,\sigma$.

A displacement drawn from this model is exactly a Fourier series in the same basis
as the coils (Equation~\eqref{eq:curve}), with independent Gaussian coefficients of variance
\begin{equation}\label{eq:stochvar}
\sigma_0^2=\sigma^2\ell\sqrt\pi,\qquad\sigma_m^2=2\sigma^2\ell\sqrt\pi\,\exp\bigl(-\pi^2m^2\ell^2\bigr),\quad m\ge1,
\end{equation}
which decays so fast that only the first few modes matter, so that a manufacturing error amounts to a small random change of the lowest Fourier coefficients of each coil.

We consider two estimates of the expected squared flux, and since both are sums of squares, the solver of Section~\ref{sec:solver} applies unchanged. As in SIMSOPT, the limits are imposed on the unperturbed coils, and the residuals are not reweighted.

The \emph{sample average approximation} (SAA) replaces the expectation by an average over $N_s$ perturbed coil sets drawn
once before the solve,
\begin{equation}\label{eq:saa}
F_{\mathrm{SAA}}(x)=\frac1{N_s}\sum_{i=1}^{N_s}\|r_B(x,\bm\delta_i)\|^2+w_{\mathrm{gauge}}R_{\mathrm{gauge}}
+w_{\mathrm{arc}}R_{\mathrm{arc}}.
\end{equation}
This estimate makes no approximation in the error size, but
its cost grows with $N_s$, and with few samples the optimizer fits the samples rather than the distribution.

The \emph{linearized expected value} (LIN) keeps the nominal residuals and adds, for each low Fourier coefficient
$X_{j,\nu}$ of coil $j$, the derivative of the flux residuals with respect to that coefficient, scaled by the size $\sigma_{m(\nu)}$ of the error in its mode $m(\nu)$,
\begin{equation}\label{eq:lin}
F_{\mathrm{LIN}}(x)=\|r_B(x)\|^2+\sum_{j}\sum_{\nu}\sigma_{m(\nu)}^2\Bigl\|\frac{\partial r_B}{\partial X_{j,\nu}}\Bigr\|^2
+w_{\mathrm{gauge}}R_{\mathrm{gauge}}+w_{\mathrm{arc}}R_{\mathrm{arc}}.
\end{equation}
The second term is the sum of the variances that the errors add to the residuals, which is the mean increase of the squared flux. The sum over $j$ runs over the base
coils for systematic errors and over all coils for statistical ones, and at $\ell=0.5$ the modes up to $m=1$ suffice. Although it looks like a
first-order approximation, Equation~\eqref{eq:lin} is exact up to $O(\sigma^4)$, because the second-order term that it drops vanishes for errors that are the same in every direction. The reason is that the Biot-Savart field of a coil is a sum over its current elements, each component of the field of an element is a harmonic function of the position of that element, and the part of the term in which a displacement also turns the elements averages to zero (Appendix~\ref{app:stochexact}). 
The sample average and its gradient agree with SIMSOPT's on the same samples to rounding error, and the linearized value agrees with Monte Carlo estimates (Appendix~\ref{app:stoch}).

The linearized formulation is also cheap, as a linearized solve takes only two to three times as long as a deterministic one, whereas a sample average over 64 samples takes up to an order of magnitude longer (Appendix~\ref{app:stoch}). Compared with SIMSOPT on the same node the gap is much larger, since one \XCoil evaluation, including the Jacobian, costs one to two orders of magnitude less
than SIMSOPT's stochastic objective and gradient, and SIMSOPT's stochastic solves take several minutes on eight cores without meeting every limit. On LP-QH, the one configuration where both codes reach a similar expected field error,
SIMSOPT needs about a hundred times more wall time and still violates two of the limits.

\subsubsection{Robustness}\label{sec:stochrob}

We score every design by its expected field error over new error samples and compare each stochastic design with the
deterministic design from the same start (Appendix~\ref{app:stoch}). At 1\,cm the
linearized and the deterministic designs differ by about one percent in either direction, but the gain grows with the error size, and at the largest size every start of both LP-QA and LP-QH improves. The sample average overfits
with 16 samples and approaches the linearized designs only with 64, at several times the cost, which makes the linearized expected value the better choice. The gains remain modest, 4\,\% on LP-QA and 7\,\% on LP-QH at the largest error size. We did not test what limits them. The companion paper~\cite{gil2026letter} studies how the tolerance of a design to coil errors depends on its plasma.

%======================================================================================================
\subsection{A coil database for QUASR and ConStellaration}\label{sec:quasr}

We now use the solver to build a coil database and a model that predicts coil sets from the plasma boundary. The
physics studies of the database are the subject of the companion paper~\cite{gil2026letter}.

The database covers 161{,}192 QUASR configurations and 32{,}156 quasi-isodynamic configurations of
ConStellaration~\cite{cadena2025constellaration}, selected as described in Appendices~\ref{app:filter} and~\ref{app:cst}. Each configuration is solved once, from a single start, at
three to five neighbouring numbers of coils, on the Fourier ladder (Appendix~\ref{app:dbset}).

The limits that suit a reactor are not settled, so we ran five scans with different limits (Table~\ref{tab:scans}). All of them keep the coils 1.3\,m from the plasma, the smallest gap of ARIES-CS, and 0.7\,m from each other. Scan~1 is a baseline with long coils and a loose curvature limit, whereas scans~2 and~3 ask for shorter and simpler coils, scan~4 adds limits on torsion, nonconvexity
and force, and scan~5 applies the limits of scan~2 to ConStellaration. Together the scans hold 2.04 million designs, of which 1.20 million are feasible. Every design is evaluated independently of the solver, and its vacuum field is analysed on
nine flux surfaces, on which the rotational transform, the quasisymmetry error and the
Boozer spectrum of the field strength are stored (Appendix~\ref{app:records}). Appendix~\ref{app:db} also gives the distributions of the designs, the cost of the scans and comparisons with the coil sets of QUASR and
CoilStellaration.

\subsubsection{Coil sets predicted from the boundary}\label{sec:hybrid}
\begin{figure}[!htb]\centering
\includegraphics[width=\textwidth]{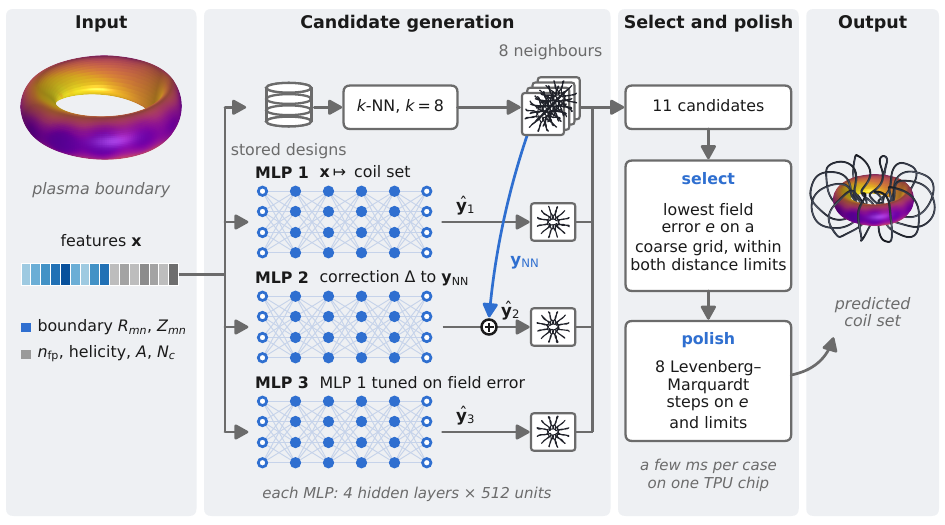}
\caption{Structure of the model that predicts coil sets from the plasma boundary. The boundary coefficients and a few
global parameters enter on the left. Eleven candidate coil sets are formed from the stored designs of the eight nearest training configurations and the outputs of three networks. The candidate with the smallest field error among those that
keep both distance limits is then refined by eight Levenberg-Marquardt steps. The renderings show QUASR configuration 390310, with the plasma boundary coloured by the field strength, and one of its coil designs from the database.}\label{fig:model}
\end{figure}

Once we generated this coil database, we realized that we could train a machine learning (ML) model to predict the coil set of a configuration directly from its plasma boundary in a small fraction of the time of an XCoil solve. Figure~\ref{fig:model} sketches the ML model we built, and Appendix~\ref{app:model} gives its details.

The main difficulty is that a network can only learn a coil set that has a unique description, and the Cartesian
coefficients of Section~\ref{sec:coils} do not provide one. The same coil shape at another toroidal angle, or on a device of another size, has completely different coefficients, so we describe every base coil relative to the device, by the offsets of its centroid, the Fourier coefficients of its shape in a local frame that turns with the coil, and its current relative to the first coil, all lengths divided by the minor radius.

For each \emph{case}, that is, each configuration, scan and coil count, the ML model forms eleven candidate coil sets from the feasible high-performance designs of the training configurations. Eight are simply the stored designs of the nearest training configurations of the same kind, measured by their boundary coefficients, while the other three come from neural networks. Of these, one predicts the coil set directly, one corrects the nearest stored design, and the third is the first network fine-tuned on the field error of its own coils. Among the eleven candidates, the model keeps the
one with the smallest field error that satisfies both distance limits and polishes it with a few Levenberg-Marquardt steps. In the rest of this paper the ML model is this whole procedure, including the polish. On the test cases whose stored design is feasible and high-performance, the kept candidate is a stored neighbour design in about two thirds of the cases and the output of one of the networks in the others.

On test cases whose stored design is feasible and high-performance, the coil sets of the ML model usually retain both distance constraints (Table~\ref{tab:hybrid}), but their field error is several times that of the
stored design, and the XCoil-solved designs reach $e\le10^{-3}$ far more often. However, the ML model takes a few milliseconds per case, two orders of magnitude
less than an XCoil solve. Its coil sets match the stored designs closely in length, curvature and coil-surface distance, while their field error is larger by a median factor of 3.4 (Appendix~\ref{app:hybridr2}).

Lastly, to use this ML model to bootstrap to an even larger database, we need to provide new QUASR-like vacuum stellarators for it to use as inputs. 
% To extend the database we need new configurations that resemble QUASR's.
Simple ways of sampling boundaries produced shapes that are hard to fit with coils and not quasisymmetric, and the model works well only close to configurations it has seen (Appendix~\ref{app:model}). We therefore create each new configuration by mixing the boundaries of three neighbouring QUASR configurations of the same class and similar quasisymmetry error. These boundaries behave like QUASR's own in full solves, and in this way the model has produced coil sets for 25.7 million new
configurations at five coil counts each, 128 million coil sets in all, under the limits of scan~2. About a quarter of them keep every limit, and the whole generation took a few hundred TPU chip-hours.

\begin{table}[!htb]\centering\small
\caption{Coil sets predicted from the boundary, on the held-out test set. \emph{ML model} are the coil sets of the model of Figure~\ref{fig:model}, and \emph{solved} are the
 XCoil designs of the same cases. \emph{Distances} counts the cases with valid, unlinked coils that retain both distance
limits, \emph{limits} those that also satisfy the limits on length, curvature and mean squared curvature, \emph{within 5\,\%} those that miss none of these five thresholds by more than 5\,\%, and $e\le10^{-3}$
those that retain the distances with $e\le10^{-3}$. The time is per case on one TPU v5e chip. \emph{Feasible high-performance} are the 52{,}960 cases whose  XCoil design is feasible and
high-performance, and \emph{all} are the 389{,}620 cases at every coil count of every scan. Bootstrap 95\,\% intervals
are below one percentage point.}\label{tab:hybrid}
\begin{tabular}{llrrrrrr}\toprule
cases & coil sets & distances & limits & within 5\,\% & $e\le10^{-3}$ & median $e$ & time (ms)\\\midrule
\multirow{2}{*}{\makecell[l]{feasible\\high-performance}} & ML model & 89\,\% & 77\,\% & 89\,\% & 38\,\% & $1.4\times10^{-3}$ & 2.6\\
 & solved & 99.8\,\% & 99.8\,\% & 100\,\% & 95\,\% & $4.4\times10^{-4}$ & 566\\\midrule
\multirow{2}{*}{all} & ML model & 72\,\% & 29\,\% & 43\,\% & 5.8\,\% & $3.0\times10^{-2}$ & \\
  & solved & 68\,\% & 66\,\% & 91\,\% & 13\,\% & $6.4\times10^{-3}$ & \\\bottomrule
\end{tabular}
\end{table}

%======================================================================================================
\section{Discussion and limitations}\label{sec:discussion}

\XCoil turns a stage-two coil optimization from minutes into well under a second, while it enforces the engineering limits as hard constraints and keeps the coils unlinked. Because no weight has to be tuned, the same settings work for every configuration, which was as important as the raw speed for a database of two million designs. The speed relies on an objective that is a sum of many residuals, so that the Gauss-Newton model has high rank, and further quality measures should therefore enter as residuals or as constraints rather than as a few scalar terms. The coils are filaments
sampled at a fixed number of points, and the distance and force limits use smooth, conservative surrogates with small
margins, which guarantee the hard limits at the price of a slightly larger field error than the exact optimum and also absorb the rounding errors of single precision, in which most of the database was solved.

The method is local and makes no attempt at a global search. Moreover, the problem of Equation~\eqref{eq:problem} minimizes the field error and only bounds the shape of the coils, so its designs end at their limits (Appendix~\ref{app:dbsize}). The margins $\xi$ and $\xi_d$ of Section~\ref{sec:constraints} are a few percent and only absorb the solver tolerance and rounding errors, so a user who wants an engineering margin has to tighten the thresholds themselves. 
Torsion, nonconvexity and forces
enter only as limits, and the coils have no finite cross-section beyond the conductor radius used for the self-force.
When the limits are too tight, the problem has no feasible point, and the penalty parameter then rises to its maximum while the solve runs to its iteration cap. A caller can detect this from the returned violation, but such solves are slow.
% The fields are vacuum
% fields on a fixed boundary, so plasma currents are neglected and the boundary cannot adapt to the coils as in
% single-stage optimization.
Finally, stochastic optimization gains only modestly at the error sizes, limits, and vacuum stellarators
used for benchmarking.

The database holds two million solved coil designs for 193{,}348 configurations,
several times more than the coil sets of QUASR and more than forty times the coil sets of
CoilStellaration. Unlike these collections, it holds every design to one common set of hard engineering limits and records the final self-consistent flux surfaces of every design, evaluated independently of the solver. Each of its coil sets took more than a thousand times less device time than one of CoilStellaration's, and compared with a typical
CoilStellaration coil set, our designs have a smaller field error and shorter, less curved coils in most cases
(Appendix~\ref{app:cstcmp}). The database can therefore serve as a benchmark for coil codes and for predictors of coil difficulty, and
as training data for models like that of Section~\ref{sec:hybrid}, whose 128 million predicted coil sets can screen new configurations for the difficulty of their coils
before any solve.

Since each item was solved from a single start, the absence of a feasible design does not prove that none exists. The limits were chosen at the scale of ARIES-CS, and other limits give other answers, which
is why the database contains several scans. QUASR's own coils reach smaller field errors than ours on most configurations,
because QUASR optimized each boundary together with its coils and allowed much longer coils, whereas our designs answer a stricter question on a fixed boundary. Finally, the ML-predicted coil sets have several times the field error of
the solved designs and need solved configurations close to their target, and they are therefore best used to screen configurations or to start solves, not to replace them.

%======================================================================================================
\section{Conclusion}\label{sec:conclusion}

Stage-two coil optimization has long been a slow and hand-tuned step of stellarator design, but our code can now perform a fixed-weight coil optimization in tens of milliseconds. This is about a thousand times less than with existing codes, and a complete solve that ends inside hard engineering limits takes about a second, with no weight to tune
and no coil passing through another. A million complete XCoil optimizations fit into about a hundred GPU-hours. The
speed carries over to the analysis of the field and to robust design, where linearized stochastic optimization against manufacturing errors costs only two to three deterministic solves.

With this speed we have built what is, to our knowledge, by far the largest stellarator coil database to date, with two million solved coil designs for 193{,}348 QUASR and ConStellaration configurations, all held to the same engineering limits and
each with the flux surfaces and quasisymmetry of its vacuum field. A simple ML model trained on it predicts
coils from the boundary in milliseconds and has extended the database to 128 million coil sets for
25.7 million new configurations. Questions about whole populations of stellarators, such as which of them admit buildable coils and why,
can now be addressed, and the companion paper~\cite{gil2026letter} takes up several of them.

\section*{CRediT authorship contribution statement}
P.~F.~Gil contributed the conceptualization, the methodology, the software and the review and editing of the
manuscript. A.~A.~Kaptanoglu contributed the conceptualization, the software, the investigation, the data curation and
the original draft.

\section*{Declaration of competing interest}
A.~A.~Kaptanoglu reports outside consulting activity with Stellarex Energy, which has no overlap with the work
reported in this paper. The authors declare no other known competing financial interests or personal relationships
that could have appeared to influence the work reported in this paper.

\section*{Acknowledgements}
The authors acknowledge support from a Google Award for Machine Learning Research and Education with TPUs and a Google.org Impact Challenge AI for Science award, for
the project ``Transport-consistent optimization of high-beta stellarators''.
This work was facilitated through the use of the Tillicum GPU cluster at the University of Washington, operated by
UW-IT Research Computing. This work used the DeltaAI system at the National Center for Supercomputing Applications,
award OAC 2320345, through allocation PHY260492 from the Advanced Cyberinfrastructure Coordination Ecosystem: Services
\& Support program, ACCESS, which is supported by National Science Foundation grants \#2138259, \#2138286, \#2138307,
\#2137603 and \#2138296.

\section*{Data availability}
The coil database of Section~\ref{sec:quasr} with its data dictionary are available at \url{https://doi.org/10.5281/zenodo.25127497}. The code of \XCoil
is available at \url{https://github.com/PedroFranciscoGil/XCoil} under the MIT license, and this paper uses its
version 2.1.0.

\appendix
\makeatletter
% elsarticle numbers appendix sections as "Appendix A", which would double the word in "Appendix~\ref{...}". The
% headings keep the word, a reference gives the letter alone, and figures and tables keep their running numbers.
\gdef\thesection{\@Alph\c@section}
\def\@seccntformat#1{\@ifundefined{fc@secprefix@#1}{}{\csname fc@secprefix@#1\endcsname}%
  \csname the#1\endcsname\@seccntDot\hskip 0.5em}
\def\fc@secprefix@section{Appendix~}
\gdef\thefigure{\arabic{figure}}
\gdef\thetable{\arabic{table}}
\makeatother
%======================================================================================================
\section{QUASR filter conditions}\label{app:filter}
There are some designs in QUASR that are not particularly attractive from a reactor point of view because of very high elongation, extreme shaping, and so forth. Therefore, we keep a QUASR configuration only if it passes every condition of Table~\ref{tab:filter}, applied to the boundary in
our Fourier representation at QUASR's own scale ($R_0\approx1$\,m). These remove very large aspect ratios $A$ and
elongations $\mathcal E$, boundaries that our representation fits poorly, self-intersecting boundaries and near-copies.
A cross-section that is not star-shaped about its centroid is checked for crossings of non-adjacent polygon
segments~\cite{shamos1976intersection}, and a crossing on any toroidal plane excludes the configuration.

To find near-duplicates, the cross-sections of configurations with equal $n_{\mathrm{fp}}$ and helicity are rescaled to
a common minor radius $a$ and resampled at $N_\ell$ points equally spaced in arclength on $N_\phi$ toroidal planes. For
two configurations 1 and 2 we then compute
\begin{equation}\label{eq:dup}
d_{\mathrm{pos}}=\max_k\,\frac{d_H\bigl(\mathcal C_k^{(1)},\mathcal C_k^{(2)}\bigr)}{a},\qquad
s_\nu=\Bigl\langle\bigl|\nabla\nu\bigr|\Bigr\rangle,\quad |\nabla\nu|^2=(\partial_\ell\nu)^2+\Bigl(\frac{\partial_\phi\nu}{R_0}\Bigr)^2,
\end{equation}
where $d_H$ is the symmetric Hausdorff distance~\cite{hausdorff1914,huttenlocher1993hausdorff} between the
cross-sections $\mathcal C_k$ on plane $k$, $\nu$ the signed normal distance between the two surfaces, $\ell$ the
arclength and $\langle\cdot\rangle$ the average over the sampled points. The second quantity bounds the normal-field error that coils made for one configuration would leave on the other, and of
two configurations with $d_{\mathrm{pos}}\le d_{\max}$ and $s_\nu\le s_{\max}$ only one is kept.

\begin{table}[!htb]\centering\footnotesize
\caption{Filter thresholds, applied in this order to the 371{,}701 configurations of QUASR, and
the number of configurations kept after each condition.}\label{tab:filter}
\begin{tabular}{lP{7.0cm}r}\toprule
condition & threshold & configurations kept\\\midrule
aspect ratio & $A_{\max}=13$ & 261{,}292\\
fit error at QUASR's scale & $\epsilon_{\max}=10^{-3}$\,m & 257{,}417\\
elongation & $\mathcal E_{\max}=10$ & 243{,}781\\
self-intersection & polygon of 256 points per cross-section & 242{,}909\\
near-duplicates & $d_{\max}=2\times10^{-2}$, $s_{\max}=10^{-2}$, $N_\phi=16$, $N_\ell=128$ & 161{,}192\\\bottomrule
\end{tabular}
\end{table}

%======================================================================================================
\section{ConStellaration's quasi-isodynamic configurations}\label{app:cst}

The fifth scan uses the ConStellaration dataset~\cite{cadena2025constellaration}, which holds 72{,}536
stellarator-symmetric configurations generated for quasi-isodynamic optimization, each with its vacuum equilibrium and
figures of merit. Quasi-isodynamicity is measured by the residual $r_{\mathrm{QI}}$ of Goodman et
al.~\cite{goodman2023qi}, a sum of squared departures of the field strength on the boundary from that of an ideal
quasi-isodynamic field. We keep a configuration if its vacuum equilibrium converged with every figure of merit, its
residual is at most $10^{-2}$, the magnitude of its edge rotational transform per field period is at least 0.1 and its
maximum elongation is at most 10, as for QUASR (Table~\ref{tab:cst}). The kept configurations have one to five field
periods and aspect ratios between four and twelve.

\begin{table}[!htb]\centering\footnotesize
\caption{ConStellaration's configurations kept after each condition, by number of field periods.}\label{tab:cst}
\begin{tabular}{lrrrrrr}\toprule
condition & $n_{\mathrm{fp}}=1$ & 2 & 3 & 4 & 5 & all\\\midrule
configurations of the dataset & 9{,}516 & 10{,}899 & 20{,}203 & 15{,}695 & 16{,}222 & 72{,}536\\
vacuum equilibrium with every metric & 9{,}414 & 10{,}829 & 20{,}141 & 15{,}592 & 16{,}076 & 72{,}052\\
residual at most $10^{-2}$ & 5{,}558 & 7{,}482 & 9{,}256 & 7{,}955 & 6{,}740 & 36{,}991\\
$|\iota_{\mathrm{edge}}|/n_{\mathrm{fp}}\ge0.1$ & 4{,}744 & 6{,}765 & 7{,}346 & 7{,}217 & 6{,}262 & 32{,}334\\
maximum elongation at most 10 & 4{,}711 & 6{,}697 & 7{,}343 & 7{,}147 & 6{,}258 & 32{,}156\\\bottomrule
\end{tabular}
\end{table}

%======================================================================================================
\section{Benchmark configurations, codes and flux surfaces}\label{app:bench}
We detail here the setups of the walltime benchmarks against other coil optimization codes, performed in Sec.~\ref{sec:speed}.

\begin{table}[!htb]\centering\footnotesize
\caption{Benchmark configurations and limits. $a$ is the effective minor radius, $N_c$ the number of coils per half
field period, $p$ the final Fourier order, $n$ the number of variables and $N_g$ the number of constraint rows. Every
row gives the limits at $a=1.70$\,m. The released benchmark files hold W7-X at its real size, with every length
scaled to $a=0.513$\,m, which leaves every reported quantity unchanged.}
\label{tab:devices}
\setlength{\tabcolsep}{2.5pt}
\begin{tabular}{lccccccccccc}\toprule
 & $a$ (m) & $n_{\mathrm{fp}}$ & $N_c$ & $p$ & $n$ & $N_g$ & $\kappa_{\max}$ (m$^{-1}$) & MSC$_{\max}$ (m$^{-2}$) &
 $d_{cc,\min}$ (m) & $d_{cs,\min}$ (m) & $L_{\max}$ (m)\\\midrule
LP-QA & 1.70 & 2 & 4 & 4 & 111 & 2{,}309 & 1.0 & 0.5 & 0.7 & 1.3 & 160\\
LP-QH & 1.70 & 4 & 4 & 7 & 183 & 2{,}309 & 1.0 & 0.1 & 0.8 & 1.0 & 160.4\\
W7-X & 1.70 & 5 & 5 & 12 & 379 & 2{,}886 & 0.75 & 0.135 & 1.0 & 1.17 & 161\\\bottomrule
\end{tabular}
\end{table}

\subsection{Codes}\label{app:codes}

All three codes start from circular coils with random Fourier perturbations drawn from one seed. SIMSOPT minimizes an equal-weight sum of quadratic penalties on the excess of the field error over $10^{-3}$ and on the violations of the five limits of Equation~\eqref{eq:g}, evaluated with its native objectives, together with its arclength penalty. It uses SciPy's
L-BFGS-B~\cite{virtanen2020scipy} on one CPU core, and an iteration is one L-BFGS-B iteration.
DESC~\cite{dudt2020desc,conlin2024constraints} bounds the quadratic flux, the coil length, the curvature and the
coil-coil and coil-surface distances with unit weights on the same GPU as \XCoil. It uses either the least-squares
trust-region method of its coil tutorial, with one Jacobian and factorization per iteration, or SciPy's L-BFGS-B with 30
correction pairs.

The single solves are compared at a common iteration count $N_{\mathrm{it}}$, the smallest number of iterations that any code ran on
a configuration, and evaluation times are averages over 200 evaluations near the start, without compilation. In the
batched runs sixteen \XCoil processes or eight DESC processes share one GPU through NVIDIA's MPS, and SIMSOPT runs eight processes on eight CPU cores. All codes run with their default
settings, and tuned settings may make SIMSOPT and DESC faster.

\subsection{Flux surfaces and Boozer coordinates}\label{app:surfbench}

\begin{figure}[!htb]\centering
\includegraphics{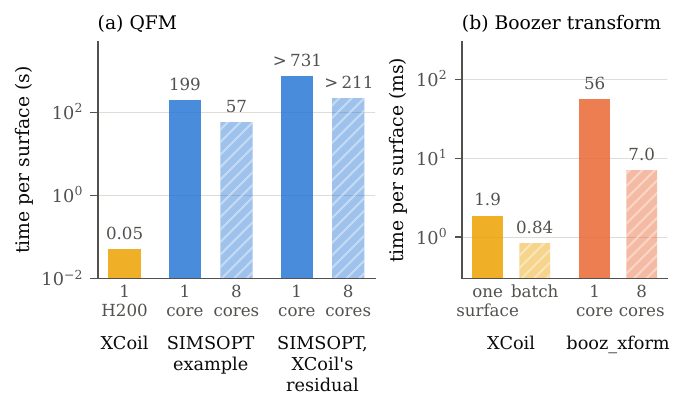}
\caption{Median time per outermost QFM and per Boozer transform on eight designs of the database of Section~\ref{sec:quasr}. A $>$ marks a median
that includes runs ending before they reached \XCoil's residual, so it is a lower bound.}\label{fig:surfbench}
\end{figure}

A quadratic-flux-minimizing surface (QFM)~\cite{dewar1994qfm} is the surface that best approximates a flux surface of a
given field. For the timings of Figure~\ref{fig:surfbench} we took eight high-performance designs of scan~1, one per
number of field periods, and solved the outermost of the nine QFMs of Appendix~\ref{app:records} with
poloidal and toroidal Fourier modes up to 24 and 32 by 128 points per half period. The Boozer transform is compared with the original booz\_xform~\cite{booz_xform}, the code that SIMSOPT calls, on CPU cores. It receives \XCoil's surface and returns the same Boozer
spectrum to within $10^{-9}$ to $10^{-4}$ of $B_{00}$. \XCoil is two to four orders of magnitude faster than SIMSOPT
for the QFM and one to two orders faster than booz\_xform for the Boozer transform.

%======================================================================================================
\section{Solver settings}\label{app:settings}

Each coil is sampled at $K=192$ uniformly spaced points, which is spectrally accurate for smooth periodic
curves~\cite{trefethen2014trapezoidal}. The weights of Equation~\eqref{eq:F} are 
$w_{\mathrm{gauge}}=10^{-3}$ and $w_{\mathrm{arc}}=10^4$\,m$^{-4}$, and the arclength threshold is $T=10^{-2}$\,m$^2$. $B_{\mathrm{ref}}$ is the area-weighted root mean square of $|\bm B|$ on the boundary for the starting coils. It stays fixed during
the solve, so that the residuals are the normal field times constant factors and their Jacobian needs no derivative of the normalization. Since the sum of the base-coil currents is fixed (Section~\ref{sec:coils}), the net poloidal current and hence the toroidal field are the same for the starting and the final coils, and the evaluation of Section~\ref{sec:cert} normalizes by the field of the final coils.

For computational speed, a Jacobian is reused for a bounded number of steps after a step with a large gain ratio, and the inner loop stops when
$\|\nabla\Phi\|_\infty\le\omega(1+\|2J\T r\|_\infty)$, at a cap on steps or trials, or when $\mu>\mu_{\max}$. The penalty
$\chi$ is raised tenfold, up to $\chi_{\max}$, if the inner loop converged but the complementarity measure
$V=\max_i|\min(-g_i,\lambda_i/\chi)|$ fell by less than a factor of four, or after three consecutive outer iterations whose inner loop did not converge and whose $V$ did not decrease, and the inner tolerance $\omega$ is divided by
ten after each converged inner loop. The reweighting multiplies each squared flux residual by
$\hat w_q\propto\sqrt{w_q}/\max(|r_{B,q}|,\epsilon_q\max|r_B|)$, normalized so that the value of $f_B$ at the current coils is unchanged, and the solve ends when the largest violation $v$ of
any hard limit is at most $v_{\mathrm{tol}}$ and $F$ changed by at most a fixed fraction over the last
outer iteration.

%======================================================================================================
\section{Effect of Fourier continuation and Fourier damping}\label{app:fourier}

\begin{figure}[!htb]\centering
\includegraphics[width=\textwidth]{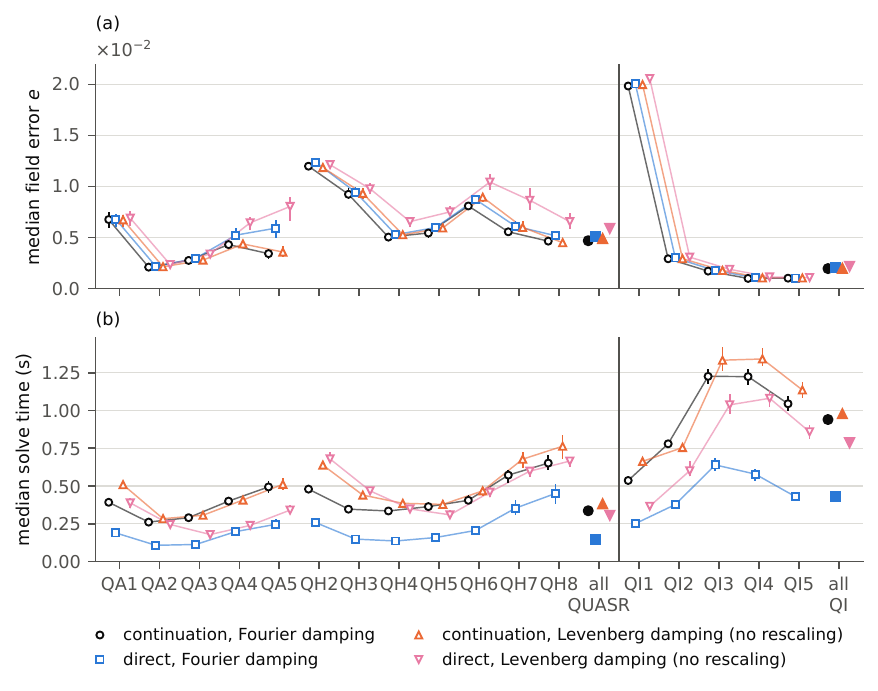}
\caption{Outcome of the four solves of Appendix~\ref{app:fourier} for each group of helicity class and number of field
periods, open markers, and for each dataset as a whole, filled markers. (a)~Median field error. (b)~Median solve time up to order 12 on one TPU chip. The groups QA$n$,
QH$n$ and QI$n$ are the quasi-axisymmetric, quasi-helical and quasi-isodynamic configurations with $n$ field periods.
Medians are weighted to the proportions of the database, and bars are 95\,\% intervals from resampling the
configurations. For the whole datasets the intervals are narrower than the markers.}\label{fig:ablation}
\end{figure}

For the paired solves of Section~\ref{sec:ladder} we drew 10{,}000 QUASR and 2{,}000 quasi-isodynamic configurations,
filtered as in Appendices~\ref{app:filter} and~\ref{app:cst}. Most of them are spread evenly over helicity, number of field periods and aspect ratio, and weights restore the
proportions of the database. Each
configuration is solved at three consecutive coil counts under the limits of scan~2, and each of these items
(Appendix~\ref{app:dbset}) is solved four times, by the ladder $4\to8\to12$ with the Fourier damping of
Equation~\eqref{eq:step}, a direct solve at order 12 with the Fourier damping, the ladder with plain
Levenberg damping $D=I$ and a direct solve with Levenberg damping. Figure~\ref{fig:ablation} gives the
median field error and the median solve time of each solve.

The Fourier damping shortens the direct solve in every group of helicity class and number of field periods, and it lowers the median field error in nearly every group, most clearly for the configurations with many field periods. The ladder lowers the field error a little further in most groups, and it takes more than twice as long as the direct solve with Fourier damping. On the quasi-isodynamic configurations the field errors of the four solves nearly coincide, and the direct solve with Fourier damping is the fastest in every group. From order 12 to 16 the median field error barely changes, while the torsion grows.

%======================================================================================================
\section{Exactness of the linearized stochastic objective}\label{app:stochexact}\label{sec:stochexact}
Linearizing the stochastic objective allows us to produce a very fast stochastic coil optimization algorithm.
We expand the perturbed flux residuals of Section~\ref{sec:stoch} around the unperturbed coils, $\bm\delta=0$, to second
order in the displacement,
\begin{equation*}
r_{B,q}(x,\bm\delta)=r_{B,q}+J_{\delta,q}\,\bm\delta+\tfrac12\,\bm\delta\T\nabla^2r_{B,q}\,\bm\delta+O(\sigma^3),
\end{equation*}
where $J_\delta$ and $\nabla^2r_{B,q}$ are the first and second derivatives of the residuals with respect to the coil
points. After squaring, summing over $q$ and taking the expectation, all terms with an odd power of $\bm\delta$ vanish,
because the errors are Gaussian with zero mean, and
\begin{equation}\label{eq:stochexp}
\mathbb E\,\|r_B(x,\bm\delta)\|^2=\|r_B\|^2+\mathbb E\,\|J_\delta\bm\delta\|^2
+\sum_q r_{B,q}\,\mathbb E\bigl[\bm\delta\T\nabla^2r_{B,q}\,\bm\delta\bigr]+O(\sigma^4).
\end{equation}
Writing $\bm\delta$ as the Fourier series of Section~\ref{sec:stoch}, with independent coefficients of variance
$\sigma_m^2$, turns the second term into the sensitivity term of Equation~\eqref{eq:lin}, so the linearized formulation
keeps the first two terms and drops the third.

The Biot-Savart law gives the field at a boundary point $\bm x_q$ as a sum over the current elements of all coils,
\begin{equation*}
\bm B(\bm x_q)=\frac{\mu_0}{4\pi}\sum_c I_c\oint\bm\gamma_c'(s)\times\nabla\phi\bigl(\bm\gamma_c(s)\bigr)\,ds,\qquad
\phi(\bm y)=\frac1{|\bm x_q-\bm y|},
\end{equation*}
where $\nabla$ acts on the position $\bm y$ of an element. A displacement moves every element and also turns and
stretches it, $\bm\gamma_c'\to\bm\gamma_c'+\bm\delta'$, so the second-order change of the integrand has two parts,
\begin{equation*}
\tfrac12\,\bm\gamma_c'\times(\bm\delta\cdot\nabla)^2\nabla\phi+\bm\delta'\times(\bm\delta\cdot\nabla)\nabla\phi.
\end{equation*}
For isotropic errors, with uncorrelated components that share one covariance
$\mathbb E[\bm\delta(s)\bm\delta(t)\T]=C(s,t)\,I$, the expectation of the first part is
$\tfrac12C(s,s)\,\bm\gamma_c'\times\nabla(\nabla^2\phi)$, which vanishes because $\phi$ is harmonic away from the element,
so that every component of the field of an element is a harmonic function of its position. The field of a single
element is divergence-free but not curl-free, so this follows from $\phi$ and not from the field equations of the coil.
The expectation of the second part has the components $\partial_sC(s,t)|_{t=s}\,\varepsilon_{iab}\,\partial_a\partial_b\phi$,
which vanish because the Hessian of $\phi$ is symmetric, and also because $\partial_sC(s,t)|_{t=s}=0$ for the
stationary covariance of Equation~\eqref{eq:kernel}. Since $r_{B,q}$ is linear in $\bm B$, with $B_{\mathrm{ref}}$ and the
boundary held fixed, $\mathbb E[\bm\delta\T\nabla^2r_{B,q}\bm\delta]$ vanishes, although the contributions of the
individual Cartesian components do not vanish separately. The argument holds point by point along each coil, so it
applies unchanged to the $K$ sample points of Section~\ref{sec:coils}. It covers systematic and statistical errors alike,
since rotating an isotropic displacement onto a symmetric copy leaves it isotropic, but not errors that are larger in
some directions than in others, such as radial errors alone. Since the third-order terms vanish as well,
Equation~\eqref{eq:lin} is exact up to $O(\sigma^4)$, and the fourth-order terms that remain do not vanish.
Because the statistical errors are isotropic and independent across the symmetric copies, and the systematic errors
repeat on every copy, the expected squared normal field is also
the same at every symmetric image of a boundary point, and the half-period grid of Section~\ref{sec:objective} therefore
gives an unbiased estimate of the mean over the full torus, over which SIMSOPT's stochastic example integrates.

%======================================================================================================
\section{Cost and robustness of stochastic solves}\label{app:stoch}
After implementing the linearization, we validated the accuracy and computational efficiency.
On every design of Section~\ref{sec:stochrob}, the linearized
expected value agrees with a Monte Carlo estimate over 1{,}024 samples to within 0.11\,\% of the error-induced part of
the squared flux up to $\sigma=3$\,cm, and to within 0.71\,\% on LP-QA and 1.06\,\% on LP-QH at 10\,cm, the largest error
size of Section~\ref{sec:stochrob}. The nonlinear part of the difference grows roughly as $\sigma^2$, as the fourth-order
remainder predicts. A plain sample average could not resolve this agreement, since the standard error of its
error-induced part is 1.5 to 2.8\,\% of that part at 1{,}024 samples. The estimate therefore draws the samples in pairs of
opposite sign and uses the linearized residuals $r_B+J_\delta\bm\delta$ on the same samples as a control variate. Their
squared norm has the exact mean $\|r_B\|^2+\mathbb E\,\|J_\delta\bm\delta\|^2$ over all modes, so only the difference
between the squared norms of the perturbed and the linearized residuals is sampled, with a standard error below
0.01\,\% of the error-induced part up to 3\,cm and below 0.08\,\% at 10\,cm. Keeping only the modes up to $m=1$ changes
the linearized value by less than 0.01\,\%. The gains reported in Section~\ref{sec:stochrob} do not rely on this
accuracy, since every design is scored with independent samples (Equation~\eqref{eq:experr}).

\begin{figure}[!htb]\centering
\includegraphics{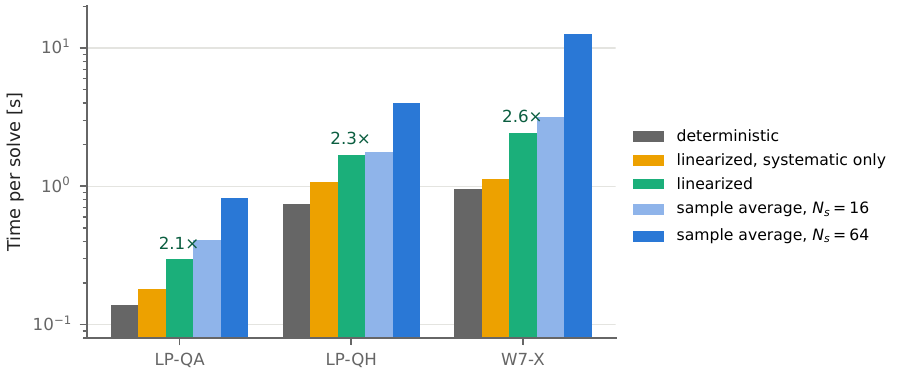}
\caption{Median time per solve of the stochastic formulations over 16 starts on the benchmark of
Table~\ref{tab:devices}, on one H200, with $\sigma=1$\,cm and $\ell=0.5$. The linearized expected value of
Equation~\eqref{eq:lin} is shown with both kinds of error and with systematic errors only, and the sample average of
Equation~\eqref{eq:saa} with $N_s$ samples. The numbers give the time of a linearized solve over that of a deterministic
solve.}\label{fig:stochcostgrid}
\end{figure}

Figure~\ref{fig:stochcostgrid} gives the median time per solve over 16 initializations on one H200. In the sample averages each
displacement $\bm\delta$ is also used with its sign reversed to reduce the variance. A linearized solve and one evaluation of its residuals with their Jacobian take roughly 2 to 6
times as long as their deterministic counterparts. 
% Since the stochastic solves do not reweight the residuals, a fairer baseline is
% the deterministic solve without reweighting, which takes 0.10, 0.59 and 0.40\,s on LP-QA, LP-QH and W7-X and raises the
% factor to 2.9 to 6.1. 
% They are times to a stationary point, which on
% LP-QA lies above $e=10^{-3}$ and on W7-X just above it, with all coil limits met.
SIMSOPT's stochastic solves with $N_s=16$ on eight cores take 4 to
10 minutes and end outside the limits. 

\begin{figure}[!htb]\centering
\includegraphics{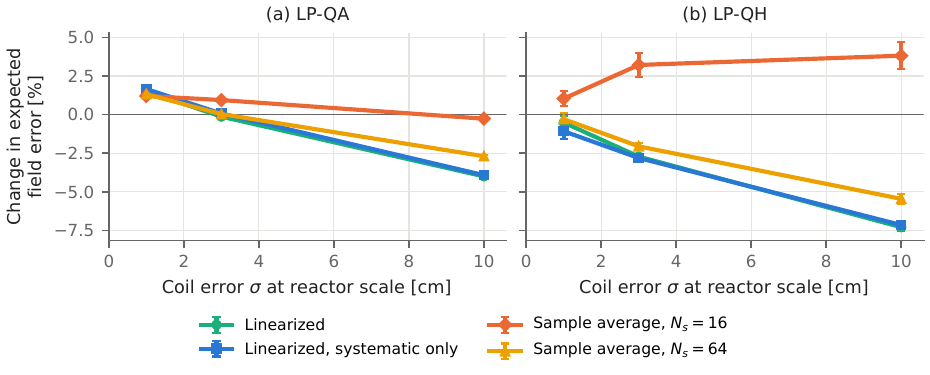}
\caption{Paired change $\Delta_i$ of Equation~\eqref{eq:robchange} in the expected field error of the stochastic designs
relative to the deterministic design from the same start, against the error size $\sigma$, on (a)~LP-QA and (b)~LP-QH.
The curves are the linearized expected value with both kinds of error and with systematic errors only, and the sample
average with $N_s=16$ and $N_s=64$. Error bars are standard errors of the mean over 16 initializations at 1\,cm and 8 initializations at 3 and
10\,cm.}\label{fig:stochsigma}
\end{figure}

Each design is scored by its \emph{expected field error} over $M=1{,}024$ samples of systematic and statistical errors on
the full torus,
\begin{equation}\label{eq:experr}
\bar e(x)=\frac1M\sum_{k=1}^{M}e\bigl(x,\bm\delta_k\bigr),
\end{equation}
where $e(x,\bm\delta_k)$ is the field error of Equation~\eqref{eq:e} for the coils of design $x$ displaced by
$\bm\delta_k$. The samples are drawn at the error size for which the design was optimized, independently of any solve,
and are the same for every design. For a start $i$, the paired change between the stochastic design $x_i^{\mathrm{sto}}$
and the deterministic design $x_i^{\mathrm{det}}$ from the same start is
\begin{equation}\label{eq:robchange}
\Delta_i=100\,\Bigl(\frac{\bar e(x_i^{\mathrm{sto}})}{\bar e(x_i^{\mathrm{det}})}-1\Bigr)\ \%,
\end{equation}
which is negative when the stochastic design is more robust (Figure~\ref{fig:stochsigma}). At the largest error size the
error-induced field is about fifteen times the nominal field error on LP-QH and grows nearly in proportion to $\sigma$,
and optimizing against systematic errors alone gives nearly the same designs.

%======================================================================================================
\section{The coil database}\label{app:db}

\subsection{Settings of the scans}\label{app:dbset}

The number of coils per half field period follows the size of the configuration,
\begin{equation}\label{eq:C0}
N_{c,0}=\max\Bigl(2,\ \mathrm{round}\Bigl(\frac{\pi R_0}{n_{\mathrm{fp}}\,\Delta\ell}\Bigr)\Bigr),
\end{equation}
with $R_0$ the major radius and $\Delta\ell=4$\,m the coil spacing along the half-period arc. Since the best coil count
is not known in advance, each configuration is solved at a window of consecutive coil counts around $N_{c,0}$. Each pair of a configuration and a coil count is an \emph{item}, solved once on
the Fourier ladder $4\to8\to12$ from a single start. In scan~1 an item whose field error at order 8 exceeded $3\times10^{-3}$ was not continued to order 12. The start is an offset of the boundary at the toroidal angle of each coil or, in scan~3, a circular coil, perturbed by
random Fourier modes of orders two to four by 0.1 to 0.3\,m, and a start with linked or nearly touching coils is replaced
by a shifted, planar or circular one. In this way scans~1 to~4 solved for 1{,}949{,}661 coil sets. Scan~5 produced 94{,}811 designs of the post-filtered 32{,}156 quasi-isodynamic configurations.

Table~\ref{tab:scans} lists the limits of each scan, and settings that it does not list are those of
Sections~\ref{sec:problem} and~\ref{sec:solver}. The coil-coil distance of 0.7\,m leaves room for the winding packs and
casings of neighbouring coils, and the limits of scan~2 also serve for scan~5, the paired solves of
Appendix~\ref{app:fourier} and the predicted coil sets.
% Scan~1 ran on NVIDIA GH200 superchips of the DeltaAI cluster in mixed precision, with sixteen
% solver processes per GPU sharing it through MPS. Scans~2 to~5 ran in single precision on preemptible Google TPU v5e nodes
% of eight chips, with one process per chip.

\begin{table}[!htb]\centering\footnotesize
\caption{Settings of the five scans. Every scan keeps a mean squared curvature MSC$_{\max}$ of 0.5\,m$^{-2}$, a coil-coil distance $d_{cc,\min}$ of 0.7\,m and a coil-surface distance
$d_{cs,\min}$ of 1.3\,m. 
% During the solve, the margins of Section~\ref{sec:constraints} tighten the curvature, MSC,
% torsion, nonconvexity and force limits by the fraction $\xi=0.03$ and raise the distance limits by the fraction
% $\xi_d=0.01$, while the evaluation checks the limits themselves. 
The force limit assumes a conductor radius of 0.4\,m. Dashes mark limits that a scan does not impose.
GH200 denotes one NVIDIA GH200 superchip and v5e one chip of a Google TPU v5e node.}\label{tab:scans}
\begin{tabular}{lccccc}\toprule
setting & scan 1 & scan 2 & scan 3 & scan 4 & scan 5\\\midrule
configurations & QUASR & QUASR & QUASR & QUASR & ConStellaration\\
items & 483{,}576 & 483{,}576 & 689{,}764 & 483{,}576 & 97{,}002\\
coil counts per configuration & 3 & 3 & 4 or 5 & 3 & 3\\
length per coil $L_{\max}$ (m) & 50 & 40 & 40 & 50 & 40\\
curvature $\kappa_{\max}$ (m$^{-1}$) & 1.0 & 0.5 & 0.25 & 0.5 & 0.5\\
torsion $\tau_{\max}$ (m$^{-1}$) & - & - & - & 0.5 & -\\
nonconvexity $\Upsilon_{\max}$ (m$^{-2}$) & - & - & - & 0.02 & -\\
force per length $\mathcal F_{\max}$ (MN/m) & - & - & - & 80 & -\\
start & offset & offset & circle & offset & offset\\
hardware & GH200 & v5e & v5e & v5e & v5e\\
precision & mixed & single & single & single & single\\\bottomrule
\end{tabular}
\end{table}

\subsection{Records of every design}\label{app:records}

Every design, and QUASR's own coil set of every configuration, is post-processed with nine QFMs
% enclosing volumes
% from that of the target down to a twenty-fifth of it, 
% and 2{,}005{,}160 designs of the five scans have such a record. 
On
each surface we store the residual, the rotational transform, the two-term quasisymmetry
error~\cite{landreman2022precise}, the mirror ratio and the specific volume, together with the spectrum $B_{mn}$ of the
field strength in Boozer coordinates~\cite{boozer1981} for $m,|n|\le16$ and the share of it that breaks
quasisymmetry~\cite{giuliani2024comprehensive}, and for the quasi-isodynamic configurations the quasi-isodynamic
residual~\cite{goodman2023qi}. For every design whose nine QFMs are flux surfaces, we also store the displacement of the
outermost QFM from the target boundary, positive outward, as the cosine series
\begin{equation}\label{eq:delta}
\delta(\theta,\phi)=\sum_{m,n}\delta_{mn}\cos(m\theta-n\,n_{\mathrm{fp}}\phi),\qquad m,|n|\le12.
\end{equation}

% The quasisymmetry error that enters the feasibility of Section~\ref{sec:cert} is averaged over those of the nine
% surfaces on which it is defined. For the quasi-isodynamic configurations, $\tilde r_{\mathrm{QI}}$ is compared with the dataset's value
% $r_{\mathrm{QI}}$ instead. Scans~1 to~4 hold 253{,}741, 327{,}693, 396{,}117 and 178{,}424 feasible designs and scan~5
% holds 45{,}886, against 129{,}411 feasible coil sets of QUASR itself. In scan~1 the coil-coil distance removes the most
% designs, and scan~4 misses the coil-surface distance far more often than the other scans.

% For the best design of each configuration, which is its feasible design of smallest field error or, where none is
% feasible, its design with valid, unlinked coils of smallest field error, we also traced field lines over 400 field periods
% from 64 seeds between the magnetic axis and slightly beyond the outboard boundary. This record covers 186{,}299 designs
% and contains the magnetic axis, the rotational transform of every line and whether the line is regular, chaotic or lost.

\subsection{Distributions of the designs and comparison with QUASR's coil sets}\label{app:dbsize}\label{app:quasrcmp}\label{sec:quasrcoils}

\begin{figure}[!htb]\centering
\includegraphics[width=\textwidth]{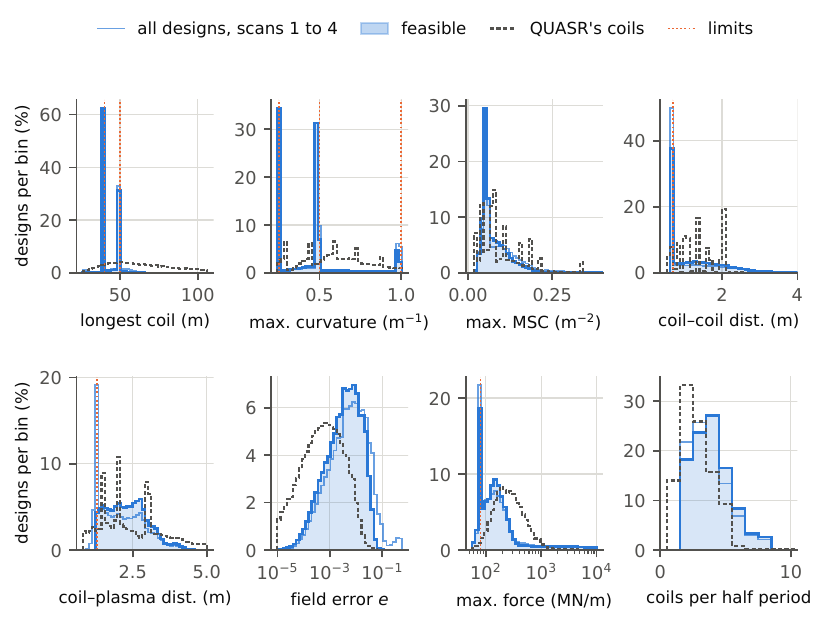}
\caption{Distributions of the final designs of scans~1 to~4 together and of QUASR's coil sets, in percent of each group
per bin over the bulk of each metric. Beyond the plotted range lie a few diverged or self-intersecting solutions. The outline shows all designs, the fill the feasible designs, and dotted lines the limits of the scans. The field error and the force are on logarithmic axes. Only QUASR configurations with one field period use more than six coils per half
period, up to 13, whereas our scans use at most eight. }\label{fig:dbhist}
\end{figure}

The final designs collect at the bounds on the longest coil, the curvature and the coil-coil distance, which are
therefore active in most solves (Figure~\ref{fig:dbhist}). QUASR designs one coil set together with each configuration
by direct coil optimization at its own coil count~\cite{giuliani2024direct,giuliani2024comprehensive}, whereas
\XCoil keeps the boundary fixed and imposes hard limits. Since QUASR's coils make the normal field vanish on the
stored boundary only at the points where it was solved, we post-process them exactly like our designs. On our Fourier representation of the stored boundary these coils leave a median field error of $4.9\times10^{-4}$, and the quasisymmetry error $\langle f_{\mathrm{QS}}\rangle$ of Section~\ref{sec:cert} is that of their field. Our distributions
are much narrower than QUASR's and cut off sharply at the limits. QUASR bounds only the total length of its coils, and
its coil sets therefore spread over much longer single coils, most of them beyond our 40 and 50\,m caps, and over wider
coil-coil and coil-surface distances. As a result, very few of QUASR's coil sets satisfy the limits of
our scans (Table~\ref{tab:quasrcmp}), and they fail scan~1 mostly on the longest coil and scan~4 nearly always on the
force. Paired with every design of a scan on the same configuration, QUASR's coils have the smaller field error and the
larger coil-surface distance in most pairs, whereas our designs have the shorter longest coil and, except in scan~3, the
smaller force.

\begin{table}[!htb]\centering\small
\caption{QUASR's 161{,}192 coil sets under the limits of each scan, and the proportion of improved designs by \XCoil,
that is, the share of the pairs of QUASR's coil set and a design of the scan on the same configuration in which our design
is better in the given metric.}\label{tab:quasrcmp}
\setlength{\tabcolsep}{4pt}
\begin{tabular}{lrrrrrrrr}\toprule
 & \multicolumn{2}{c}{QUASR sets within the limits} & & \multicolumn{5}{c}{proportion of improved designs by \XCoil}\\\cmidrule(lr){2-3}\cmidrule(l){5-9}
limits of & any $e$ & $e\le10^{-3}$ & \makecell{designs\\compared} & field error & longest coil &
\makecell{maximum\\curvature} & \makecell{coil-surface\\distance} & force\\\midrule
scan 1 & 18{,}832 & 9{,}227 & 445{,}491 & 30\,\% & 78\,\% & 19\,\% & 36\,\% & 71\,\%\\
scan 2 & 306 & 124 & 444{,}761 & 14\,\% & 91\,\% & 71\,\% & 28\,\% & 78\,\%\\
scan 3 & 0 & 0 & 614{,}648 & 5\,\% & 91\,\% & 98\,\% & 26\,\% & 46\,\%\\
scan 4 & 11 & 10 & 444{,}761 & 12\,\% & 76\,\% & 68\,\% & 12\,\% & 99\,\%\\\bottomrule
\end{tabular}
\end{table}

\subsection{Cost}\label{app:dbcost}

\begin{figure}[!htb]\centering
\includegraphics[width=\textwidth]{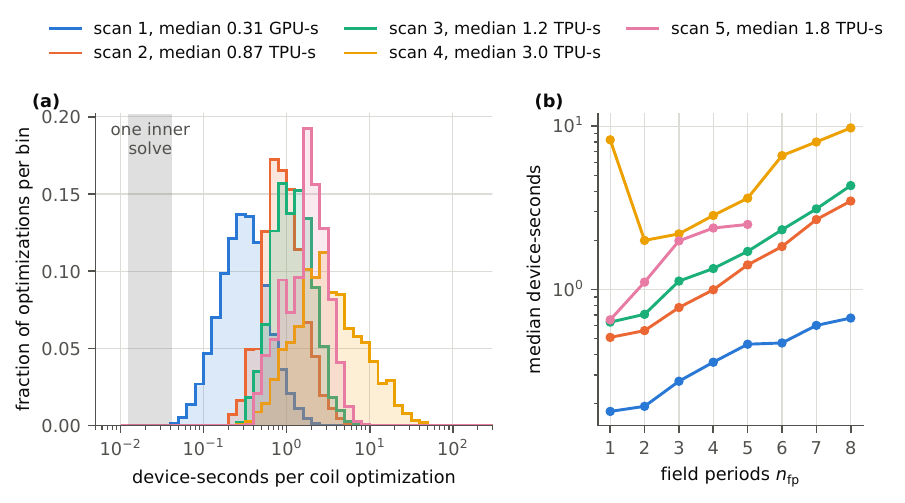}
\caption{Device time per coil optimization in the five scans. (a)~Distribution, with the grey band for one inner
solve of \XCoil on the benchmark configurations at the batch throughput of Section~\ref{sec:speed}, 13 to 42\,GPU-milliseconds. (b)~Median by number of field periods.}\label{fig:dbcostdist}
\end{figure}

A coil optimization walltime
varies by more than a factor of ten within each scan (Figure~\ref{fig:dbcostdist}) and grows with the number of field
periods from two on. The field at every boundary point and the coil-coil distances are sums over all $2n_{\mathrm{fp}}N_c$ coils of the device, and the cost of one step grows with this number. Since the number of coils per half period does not fall below two, this total grows severalfold from one field period to eight. 
Scan~4 has the widest distribution, because its force limit is active on nearly every design, and with
one or with six or more field periods its outer loop needs several times as many iterations and often reaches its iteration cap. In total, the optimizations, the computation of the flux surfaces and the database studies used about
100 GPU-hours and 2{,}000 TPU-hours, the latter on TPU v5e chips that are much slower than the H200 or GH200 GPUs, but were far
more readily available.

\subsection{Comparison with CoilStellaration's coil sets}\label{app:cstcmp}

CoilStellaration~\cite{ewers2026coilstellaration} starts each coil set from a current potential on a winding surface,
cuts it into filaments and refines them with DESC~\cite{dudt2020desc} by an augmented Lagrangian method at Fourier order
seven. It weighs the total coil length against the normal field and imposes the coil-coil distance, the coil-surface
distance, and the curvature as hard constraints with bounds drawn at random for each coil set, but it does not penalize or bound the
length of each coil, torsion, nonconvexity, or force, and it has no constraint against linked coils. We evaluate its
coil sets that meet its own requirements and have no linked coils together with our designs of scan~5, as in
Section~\ref{sec:cert}. 
% Our evaluation reproduces its distances to within 0.3\,\%, and its own field error has a
% Spearman rank correlation of 0.994 with ours.

\begin{figure}[!htb]\centering
\includegraphics[width=\textwidth]{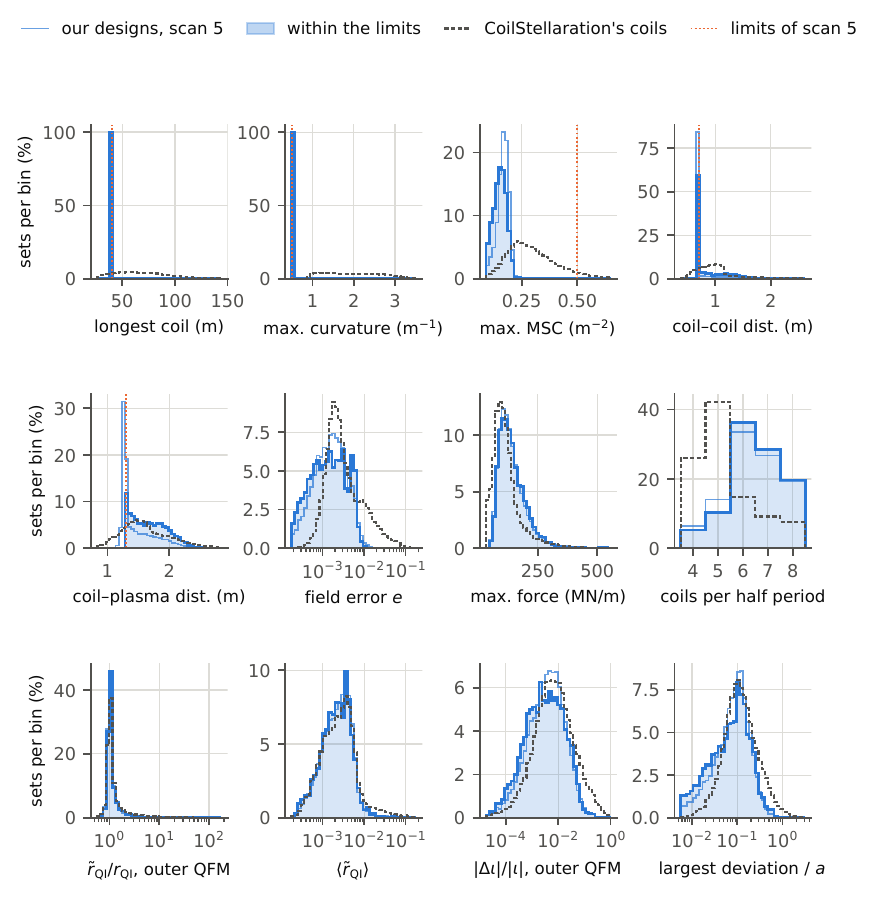}
\caption{Distributions of the designs of scan~5 and of CoilStellaration's coil sets that meet its own requirements,
without linked sets, on the 4{,}183 stellarators that both use, in percent of each group. The outline shows all of
our designs, the fill those within the limits of scan~5, the dashed outline CoilStellaration's coil sets and dotted lines
the limits. The bottom row comes from QFMs of the coil field computed for both groups with the settings of scan~5 and
shows the quasi-isodynamic residual on the outermost QFM relative to the target's, its volume average, the relative error
of the edge rotational transform and the largest deviation of the outermost QFM from the target. The field error and the bottom row are on logarithmic axes.}\label{fig:csthist}
\end{figure}

None of CoilStellaration's coil sets satisfies every limit of scan~5, as they have longer, more curved and more widely
spaced coils (Figure~\ref{fig:csthist}). Paired on the same configuration and coil count, our design has the simpler coils
and, in most pairs, the smaller field error, while CoilStellaration's has the smaller force and the larger coil-coil
distance (Table~\ref{tab:cstcmp}). Both groups keep the target's quasi-isodynamic residual at the median, but
CoilStellaration's coil sets have a longer tail towards larger residuals and rotational-transform errors. By the feasibility
rule of the database, which ignores length and curvature, about two thirds of CoilStellaration's unlinked coil sets are
feasible, against about a third of our designs on the same configurations. The share that is feasible and also has $e\le10^{-3}$ is about three times larger for our designs.

CoilStellaration reports about 1.3 CPU-hours per refinement with DESC~\cite{ewers2026coilstellaration}, whereas one optimization of our scan~5 took about three seconds of one TPU v5e chip, including start-up, compilation and idle time.
% At Google Cloud's on-demand prices of November 2026, one
% refinement of CoilStellaration costs at least \$0.037 and one of our optimizations \$0.00092, so ours takes at least
% 1{,}695 times less device time and costs at least 40 times less, or 81 times less at preemptible prices. Since the two
% solve different problems, this bounds the cost of a coil set in each database rather than comparing the solvers.

\begin{table}[!htb]\centering\small
\caption{CoilStellaration's coil sets that meet its own requirements against our design on the same configuration and coil
count, on 2{,}908 of the 4{,}183 shared configurations, with the share of pairs in which our design is better in each
metric. The first row compares every such coil set with our design, and the second takes, for each configuration and coil count,
only the CoilStellaration coil set of smallest field error. The last column compares $\tilde r_{\mathrm{QI}}$.}\label{tab:cstcmp}
\setlength{\tabcolsep}{2.4pt}\footnotesize
\begin{tabular}{lrrrrrrrrrr}\toprule
 & & \multicolumn{9}{c}{proportion of improved designs by \XCoil}\\\cmidrule(l){3-11}
 & pairs & \makecell{field\\error} & \makecell{longest\\coil} & \makecell{maximum\\curvature} & \makecell{weighted\\torsion} & \makecell{non-\\convexity} & \makecell{coil-coil\\distance} &
\makecell{coil-surface\\distance} & force & $\tilde r_{\mathrm{QI}}$\\\midrule
all pairs & 19{,}517 & 62\,\% & 86\,\% & 100\,\% & 90\,\% & 89\,\% & 30\,\% & 50\,\% & 7\,\% & 50\,\%\\
\makecell[l]{their best\\coil set} & 4{,}859 & 39\,\% & 94\,\% & 100\,\% & 93\,\% & 95\,\% & 43\,\% & 44\,\% & 10\,\% & 38\,\%\\\bottomrule
\end{tabular}
\end{table}

\subsection{Details of the ML model for coil prediction}\label{app:model}

Each configuration is assigned, with all of its designs, to a training set of four fifths or a test set of one fifth,
as in the companion paper~\cite{gil2026letter}. The model reads the number of field periods, the helicity, the Fourier
order and aspect ratio of the boundary, the coil count and its position in the window, the scan, and all of the Fourier
coefficients $R_{mn}$ and $Z_{mn}$ of the boundary up to order 12, divided by the minor radius. 
A network and a nearest-neighbour search both need a description of a coil set that is unique and changes little between similar configurations. The Cartesian coefficients of Equation~\eqref{eq:curve} do not provide one, because they change with the toroidal position of a coil, with the size of the device and with the point at which the parametrization of the curve starts, none of which changes the shape of the coil. The canonical form of Section~\ref{sec:hybrid} removes these freedoms. The centroid gives the position of a coil, the local frame at the centroid gives its orientation, and the Fourier coefficients in that frame describe its shape alone.
In this form, the toroidal offset of each centroid is measured in units of the coil
spacing, the shape is expanded to order 12 in a local radial, toroidal and vertical frame, and sets with fewer than eight
base coils are padded and masked. 

From the training configurations the model uses only the feasible high-performance designs of scans~1 to~4, about 200{,}000 designs, because it should reproduce good coil sets and the other designs include failed solves. These designs are the stored designs among which the neighbours are searched, and the networks are trained on nine tenths of them with the last tenth held out for validation. The test set contains every case of the test configurations, whether its stored design is feasible and high-performance or not, and Table~\ref{tab:hybrid} reports both groups. The eight nearest neighbours share
the number of field periods, helicity, coil count and scan, with distances measured in the standardized boundary
coefficients. The three networks are fully connected with four hidden layers of 512 units, and the fine-tuning of the
third network penalizes the limits as well as the field error. The candidates are compared on a coarse grid, and eight
Levenberg-Marquardt steps on the normal field and the limits then polish the centroids, low-order shape modes and
currents of the chosen one. Over all test cases the chosen candidate is more often the output of a network than a stored neighbour design. One reason is that about a quarter of the test cases have no training design with the same number of field periods, helicity, coil count and scan, so that the choice is then among the networks only.

New boundaries sampled in a principal-component basis, from a Gaussian mixture or by mixing two parents with noise,
were hard to fit with coils and not quasisymmetric, and tests that withheld aspect ratios or numbers of field periods
from training showed that the model needs solved configurations close to its target. 
Each new configuration is therefore a weighted mean of the boundary Fourier coefficients of three QUASR configurations of the same class and band of quasisymmetry error. The first is drawn at random, and the other two are drawn at random among its 30 nearest neighbours. Together the new configurations span
the 1st to 50th percentiles of the quasisymmetry error of each class at QUASR's aspect ratios and between them. Of the
resulting 128 million coil sets, 30.0 million keep every limit and 6.6 million keep the distances with $e\le10^{-3}$. The
model takes about 1.7\,ms per case on one H200, and the whole generation, including the grading of every
coil set, took about 270 TPU v5e chip-hours.

\subsection{Accuracy of the ML-predicted coil sets compared with the XCoil designs}\label{app:hybridr2}

Since the model of Section~\ref{sec:hybrid} builds its own coil set, we measure its accuracy by how closely its metrics follow those of
the XCoil design of the same case (Table~\ref{tab:hybridr2}). For each metric $y$, such as the field error or the length of the longest coil, we compare the value $\hat y_i$ of the predicted coil set of case $i$ with the value $y_i$ of the \XCoil design of the same case, both as base-10 logarithms. With $\ell_i=\log_{10}y_i$, $\hat\ell_i=\log_{10}\hat y_i$ and $\bar\ell$ the mean of the $\ell_i$, the coefficient of determination is
\begin{equation}\label{eq:r2}
R^2=1-\frac{\sum_i(\hat\ell_i-\ell_i)^2}{\sum_i(\ell_i-\bar\ell)^2},
\end{equation}
with no fitted line. It is one for exact agreement, zero for a prediction no better than the mean and negative for a worse one. A few cases of large error can account for most of the sums in Equation~\eqref{eq:r2}. The sums therefore leave out the 1\,\% of cases of largest $|\hat\ell_i-\ell_i|$, and $\bar\ell$ is the mean over the remaining cases. We also give the Spearman rank correlation $\rho$ of $\hat y_i$ with $y_i$ over every case. On the feasible high-performance cases the model predicts the geometry well, with
$R^2$ between 0.79 and 0.98 for the lengths and curvatures, and of 0.68 and 0.92 for the coil-coil and coil-surface distances. The torsion, nonconvexity and largest force are predicted less closely, with $R^2$ of 0.46, 0.53 and 0.22, but still mostly agree in rank. The force differs most from that of the stored design in the 2\,\% of cases in which two coils of the predicted set lie within 0.35\,m of each other, and its $R^2$ is 0.75 over the coil sets that keep both distances. The field error agrees least, since it is larger than that of the stored design by a median factor of 3.4, which is enough to make its $R^2$ negative. The factor also varies widely, and the ranks agree
only in part. The network of the companion paper~\cite{gil2026letter}, trained for this purpose, predicts the field error that a solve
reaches with an $R^2$ of about 0.9.

Over all cases the agreement is poor because the model is built from feasible high-performance designs only. Of the stored designs of all cases, 41\,\% are not feasible and 39\,\% have $e>10^{-2}$, and the model does not reproduce the metrics of such designs.

\begin{table}[!htb]\centering\small
\caption{Agreement of the metrics of the predicted coil sets with those of the stored design of the same case on the test set,
as the coefficient of determination $R^2$ of Equation~\eqref{eq:r2} and, on the feasible high-performance cases, the Spearman
rank correlation $\rho$. Every $R^2$ leaves out the 1\,\% of cases of largest error, because a few cases, in which coils of the predicted set lie far closer to each other or to the plasma boundary than in the stored design, would otherwise account for most of the squared error of the two distances. On the feasible high-performance cases, the median field error is 3.4 times the stored
design's. Cases with only convex coils are left out of the nonconvexity row.}\label{tab:hybridr2}
\begin{tabular}{lrrr}\toprule
 & $R^2$, all & \makecell{$R^2$, feasible\\high-perf.} & \makecell{$\rho$, feasible\\high-perf.}\\\midrule
field error $e$ & $-0.11$ & $-3.9$ & 0.49\\
longest coil & 0.11 & 0.83 & 0.74\\
largest curvature & $-0.41$ & 0.81 & 0.83\\
largest MSC & 0.32 & 0.79 & 0.88\\
coil-coil distance & $-1.0$ & 0.68 & 0.84\\
coil-surface distance & $-3.4$ & 0.92 & 0.96\\
total length & 0.92 & 0.98 & 0.98\\
weighted torsion & $-0.19$ & 0.46 & 0.69\\
nonconvexity & $-0.13$ & 0.53 & 0.79\\
largest force per length & $-0.02$ & 0.22 & 0.81\\\bottomrule
\end{tabular}
\end{table}

\FloatBarrier
\section*{Declaration of generative AI and AI-assisted technologies in the manuscript preparation process}
During the preparation of this work the authors used Anthropic's Claude models in order to implement and run the code
and to help revise the manuscript, including the figures and revisions of the text. The
authors take full responsibility for the content of this manuscript.

{\small\setlength{\bibsep}{2pt}
\bibliographystyle{elsarticle-num}
\bibliography{refs}}

@article{hudson1996almost,
  author  = {Hudson, S. R. and Dewar, R. L.},
  title   = {Almost-invariant surfaces for magnetic field-line flows},
  journal = {Journal of Plasma Physics},
  volume  = {56},
  number  = {2},
  pages   = {361--382},
  year    = {1996},
  doi     = {10.1017/S0022377800019309}
}

@article{henneberg_single_stage,
  author  = {Henneberg, Sophia A. and Hudson, Stuart R. and Pfefferl{\'e}, David and Helander, Per},
  title   = {Combined plasma--coil optimization algorithms},
  journal = {Journal of Plasma Physics},
  volume  = {87},
  number  = {2},
  pages   = {905870226},
  year    = {2021},
  doi     = {10.1017/S0022377821000271}
}

@article{Jorge_2024,
  author  = {Jorge, Rogerio and Giuliani, Andrew and Loizu, Joaquim},
  title   = {Simplified and flexible coils for stellarators using single-stage optimization},
  journal = {Physics of Plasmas},
  volume  = {31},
  number  = {11},
  pages   = {112501},
  year    = {2024},
  doi     = {10.1063/5.0226688}
}

@article{smiet_single_stage,
  author  = {Smiet, C. B. and Loizu, J. and Balkovic, E. and Baillod, A.},
  title   = {Efficient single-stage optimization of islands in finite-$\beta$ stellarator equilibria},
  journal = {Physics of Plasmas},
  volume  = {32},
  number  = {1},
  pages   = {012504},
  year    = {2025},
  doi     = {10.1063/5.0226402}
}

@article{Yu2024pm,
  author  = {Yu, Guodong and Liu, Ke and Qian, Tianyi and Xie, Yidong and Nie, Xianyi and Zhu, Caoxiang},
  title   = {Quasi-single-stage optimization for permanent magnet stellarators},
  journal = {Nuclear Fusion},
  volume  = {64},
  number  = {7},
  pages   = {076055},
  year    = {2024},
  doi     = {10.1088/1741-4326/ad521c}
}

@article{Yu2026qss,
  author  = {Yu, Guodong and Xie, Yidong and Liu, Hengqian and Zhu, Caoxiang},
  title   = {Quasi-single-stage optimization for advanced stellarators},
  journal = {Nuclear Fusion},
  year    = {2026},
  doi     = {10.1088/1741-4326/aec88f},
  note    = {In press. Preprint at \url{https://arxiv.org/abs/2608.03122}}
}

@article{landreman2021simsopt,
  author  = {Landreman, Matt and Medasani, Bharat and Wechsung, Florian and Giuliani, Andrew and
             Jorge, Rogerio and Zhu, Caoxiang},
  title   = {{SIMSOPT}: A flexible framework for stellarator optimization},
  journal = {Journal of Open Source Software},
  volume  = {6},
  number  = {65},
  pages   = {3525},
  year    = {2021},
  doi     = {10.21105/joss.03525}
}

@article{landreman2022precise,
  author  = {Landreman, Matt and Paul, Elizabeth},
  title   = {Magnetic fields with precise quasisymmetry for plasma confinement},
  journal = {Physical Review Letters},
  volume  = {128},
  number  = {3},
  pages   = {035001},
  year    = {2022},
  doi     = {10.1103/PhysRevLett.128.035001}
}

@article{giuliani2024direct,
  author  = {Giuliani, Andrew},
  title   = {Direct stellarator coil design using global optimization: application to a comprehensive
             exploration of quasi-axisymmetric devices},
  journal = {Journal of Plasma Physics},
  volume  = {90},
  number  = {3},
  pages   = {905900303},
  year    = {2024},
  doi     = {10.1017/S0022377824000412}
}

@article{giuliani2024comprehensive,
  author  = {Giuliani, Andrew and Rodr{\'\i}guez, Eduardo and Spivak, Marina},
  title   = {A comprehensive exploration of quasisymmetric stellarators and their coil sets},
  journal = {Journal of Plasma Physics},
  volume  = {91},
  number  = {5},
  pages   = {E128},
  year    = {2025},
  doi     = {10.1017/S0022377825000509}
}

@misc{quasr_zenodo,
  author       = {Giuliani, Andrew},
  title        = {{QUASR}: the {QUAsisymmetric} {Stellarator} {Repository}},
  year         = {2024},
  publisher    = {Zenodo},
  doi          = {10.5281/zenodo.13717741},
  howpublished = {Zenodo},
  note         = {Data set, version of 2024-09-06}
}

@article{beidler1990w7x,
  author  = {Beidler, C. and Grieger, G. and Herrnegger, F. and Harmeyer, E. and Kisslinger, J. and
             Lotz, W. and Maassberg, H. and Merkel, P. and N{\"u}hrenberg, J. and Rau, F. and
             Sapper, J. and Sardei, F. and Scardovelli, R. and Schl{\"u}ter, A. and Wobig, H.},
  title   = {Physics and engineering design for {Wendelstein} {VII-X}},
  journal = {Fusion Technology},
  volume  = {17},
  number  = {1},
  pages   = {148--168},
  year    = {1990},
  doi     = {10.13182/FST90-A29178}
}

@article{klinger2017w7x,
  author  = {Klinger, T. and others},
  title   = {Performance and properties of the first plasmas of {Wendelstein} 7-{X}},
  journal = {Plasma Physics and Controlled Fusion},
  volume  = {59},
  number  = {1},
  pages   = {014018},
  year    = {2017},
  doi     = {10.1088/0741-3335/59/1/014018}
}

@misc{jax2018github,
  author       = {Bradbury, James and Frostig, Roy and Hawkins, Peter and Johnson, Matthew James and
                  Katariya, Yash and Leary, Chris and Maclaurin, Dougal and Necula, George and Paszke, Adam and
                  VanderPlas, Jake and Wanderman-Milne, Skye and Zhang, Qiao},
  title        = {{JAX}: composable transformations of {Python}+{NumPy} programs},
  year         = {2018},
  howpublished = {\url{http://github.com/jax-ml/jax}}
}

@techreport{nielsen1999damping,
  author      = {Nielsen, Hans Bruun},
  title       = {Damping parameter in {Marquardt's} method},
  institution = {Informatics and Mathematical Modelling, Technical University of Denmark},
  number      = {IMM-REP-1999-05},
  year        = {1999}
}

@article{hestenes1969,
  author  = {Hestenes, Magnus R.},
  title   = {Multiplier and gradient methods},
  journal = {Journal of Optimization Theory and Applications},
  volume  = {4},
  number  = {5},
  pages   = {303--320},
  year    = {1969},
  doi     = {10.1007/BF00927673}
}

@incollection{powell1969,
  author    = {Powell, M. J. D.},
  title     = {A method for nonlinear constraints in minimization problems},
  booktitle = {Optimization},
  editor    = {Fletcher, R.},
  publisher = {Academic Press},
  address   = {London},
  pages     = {283--298},
  year      = {1969}
}

@article{rockafellar1973,
  author  = {Rockafellar, R. Tyrrell},
  title   = {The multiplier method of {Hestenes} and {Powell} applied to convex programming},
  journal = {Journal of Optimization Theory and Applications},
  volume  = {12},
  number  = {6},
  pages   = {555--562},
  year    = {1973},
  doi     = {10.1007/BF00934777}
}

@book{nocedal2006,
  author    = {Nocedal, Jorge and Wright, Stephen J.},
  title     = {Numerical Optimization},
  edition   = {2},
  publisher = {Springer},
  address   = {New York},
  year      = {2006},
  doi       = {10.1007/978-0-387-40065-5}
}

@book{conn1992lancelot,
  author    = {Conn, Andrew R. and Gould, Nicholas I. M. and Toint, Philippe L.},
  title     = {{LANCELOT}: A {Fortran} Package for Large-Scale Nonlinear Optimization ({Release} {A})},
  publisher = {Springer},
  address   = {Berlin},
  series    = {Springer Series in Computational Mathematics},
  volume    = {17},
  year      = {1992},
  doi       = {10.1007/978-3-662-12211-2}
}

@book{birgin2014practical,
  author    = {Birgin, Ernesto G. and Mart{\'i}nez, Jos{\'e} Mario},
  title     = {Practical Augmented Lagrangian Methods for Constrained Optimization},
  publisher = {SIAM},
  address   = {Philadelphia},
  year      = {2014},
  doi       = {10.1137/1.9781611973365}
}

@article{zhu2018focus,
  author  = {Zhu, Caoxiang and Hudson, Stuart R. and Song, Yuntao and Wan, Yuanxi},
  title   = {New method to design stellarator coils without the winding surface},
  journal = {Nuclear Fusion},
  volume  = {58},
  number  = {1},
  pages   = {016008},
  year    = {2018},
  doi     = {10.1088/1741-4326/aa8e0a}
}

@article{merkel1987,
  author  = {Merkel, P.},
  title   = {Solution of stellarator boundary value problems with external currents},
  journal = {Nuclear Fusion},
  volume  = {27},
  number  = {5},
  pages   = {867--871},
  year    = {1987},
  doi     = {10.1088/0029-5515/27/5/018}
}

@article{wechsung2022precise,
  author  = {Wechsung, Florian and Landreman, Matt and Giuliani, Andrew and Cerfon, Antoine and
             Stadler, Georg},
  title   = {Precise stellarator quasi-symmetry can be achieved with electromagnetic coils},
  journal = {Proceedings of the National Academy of Sciences},
  volume  = {119},
  number  = {13},
  pages   = {e2202084119},
  year    = {2022},
  doi     = {10.1073/pnas.2202084119}
}

@article{wechsung2022stochastic,
  author  = {Wechsung, Florian and Giuliani, Andrew and Landreman, Matt and Cerfon, Antoine and
             Stadler, Georg},
  title   = {Single-stage gradient-based stellarator coil design: stochastic optimization},
  journal = {Nuclear Fusion},
  volume  = {62},
  number  = {7},
  pages   = {076034},
  year    = {2022},
  doi     = {10.1088/1741-4326/ac45f3}
}

@article{giuliani2022singlestage,
  author  = {Giuliani, Andrew and Wechsung, Florian and Cerfon, Antoine and Stadler, Georg and
             Landreman, Matt},
  title   = {Single-stage gradient-based stellarator coil design: optimization for near-axis quasi-symmetry},
  journal = {Journal of Computational Physics},
  volume  = {459},
  pages   = {111147},
  year    = {2022},
  doi     = {10.1016/j.jcp.2022.111147}
}

@article{landreman2017regcoil,
  author  = {Landreman, Matt},
  title   = {An improved current potential method for fast computation of stellarator coil shapes},
  journal = {Nuclear Fusion},
  volume  = {57},
  number  = {4},
  pages   = {046003},
  year    = {2017},
  doi     = {10.1088/1741-4326/aa57d4}
}

@article{jorge2023singlestage,
  author  = {Jorge, Rogerio and Goodman, Alan and Landreman, Matt and Rodrigues, Jo{\~a}o and Wechsung, Florian},
  title   = {Single-stage stellarator optimization: combining coils with fixed boundary equilibria},
  journal = {Plasma Physics and Controlled Fusion},
  volume  = {65},
  number  = {7},
  pages   = {074003},
  year    = {2023},
  doi     = {10.1088/1361-6587/acd957}
}

@article{pedersen2016w7x,
  author  = {Pedersen, T. Sunn and Otte, M. and Lazerson, S. and Helander, P. and Bozhenkov, S. and
             Biedermann, C. and Klinger, T. and Wolf, R. C. and Bosch, H.-S. and {the Wendelstein 7-X Team}},
  title   = {Confirmation of the topology of the {Wendelstein} 7-{X} magnetic field to better than 1:100,000},
  journal = {Nature Communications},
  volume  = {7},
  pages   = {13493},
  year    = {2016},
  doi     = {10.1038/ncomms13493}
}

@article{hirshman1983vmec,
  author  = {Hirshman, S. P. and Whitson, J. C.},
  title   = {Steepest-descent moment method for three-dimensional magnetohydrodynamic equilibria},
  journal = {Physics of Fluids},
  volume  = {26},
  number  = {12},
  pages   = {3553--3568},
  year    = {1983},
  doi     = {10.1063/1.864116}
}

@article{dewar1998symmetry,
  author  = {Dewar, R. L. and Hudson, S. R.},
  title   = {Stellarator symmetry},
  journal = {Physica D: Nonlinear Phenomena},
  volume  = {112},
  number  = {1--2},
  pages   = {275--280},
  year    = {1998},
  doi     = {10.1016/S0167-2789(97)00216-9}
}

@article{boozer1981,
  author  = {Boozer, Allen H.},
  title   = {Plasma equilibrium with rational magnetic surfaces},
  journal = {Physics of Fluids},
  volume  = {24},
  number  = {11},
  pages   = {1999--2003},
  year    = {1981},
  doi     = {10.1063/1.863297}
}

@incollection{more1978,
  author    = {Mor{\'e}, Jorge J.},
  title     = {The {Levenberg--Marquardt} algorithm: implementation and theory},
  booktitle = {Numerical Analysis},
  editor    = {Watson, G. A.},
  series    = {Lecture Notes in Mathematics},
  volume    = {630},
  publisher = {Springer},
  address   = {Berlin},
  pages     = {105--116},
  year      = {1978},
  doi       = {10.1007/BFb0067700}
}

@book{bertsekas1982,
  author    = {Bertsekas, Dimitri P.},
  title     = {Constrained Optimization and {Lagrange} Multiplier Methods},
  publisher = {Academic Press},
  address   = {New York},
  year      = {1982}
}

@article{byrd1995lbfgsb,
  author  = {Byrd, Richard H. and Lu, Peihuang and Nocedal, Jorge and Zhu, Ciyou},
  title   = {A limited memory algorithm for bound constrained optimization},
  journal = {SIAM Journal on Scientific Computing},
  volume  = {16},
  number  = {5},
  pages   = {1190--1208},
  year    = {1995},
  doi     = {10.1137/0916069}
}

@article{liu1989lbfgs,
  author  = {Liu, Dong C. and Nocedal, Jorge},
  title   = {On the limited memory {BFGS} method for large scale optimization},
  journal = {Mathematical Programming},
  volume  = {45},
  number  = {1--3},
  pages   = {503--528},
  year    = {1989},
  doi     = {10.1007/BF01589116}
}

@misc{xla,
  author       = {{OpenXLA Project}},
  title        = {{XLA}: an open-source machine learning compiler},
  howpublished = {\url{https://openxla.org/xla}},
  note         = {Accessed October 2026},
  year         = {2026}
}

@article{ricca2011linking,
  author  = {Ricca, Renzo L. and Nipoti, Bernardo},
  title   = {Gauss' linking number revisited},
  journal = {Journal of Knot Theory and Its Ramifications},
  volume  = {20},
  number  = {10},
  pages   = {1325--1343},
  year    = {2011},
  doi     = {10.1142/S0218216511009261}
}

@article{dudt2020desc,
  author  = {Dudt, D. W. and Kolemen, E.},
  title   = {{DESC}: A stellarator equilibrium solver},
  journal = {Physics of Plasmas},
  volume  = {27},
  number  = {10},
  pages   = {102513},
  year    = {2020},
  doi     = {10.1063/5.0020743}
}

@article{conlin2024constraints,
  author  = {Conlin, Rory and Kim, Patrick and Dudt, Daniel W. and Panici, Dario and Kolemen, Egemen},
  title   = {Stellarator optimization with constraints},
  journal = {Journal of Plasma Physics},
  volume  = {90},
  number  = {5},
  pages   = {905900501},
  year    = {2024},
  doi     = {10.1017/S0022377824000655}
}

@article{panici2023desc1,
  author  = {Panici, Dario and Conlin, Rory and Dudt, Daniel W. and Unalmis, Kaya and Kolemen, Egemen},
  title   = {The {DESC} stellarator code suite. {Part} 1. {Quick} and accurate equilibria computations},
  journal = {Journal of Plasma Physics},
  volume  = {89},
  number  = {3},
  pages   = {955890303},
  year    = {2023},
  doi     = {10.1017/S0022377823000272}
}

@article{dudt2023desc3,
  author  = {Dudt, Daniel W. and Conlin, Rory and Panici, Dario and Kolemen, Egemen},
  title   = {The {DESC} stellarator code suite. {Part} 3. {Quasi-symmetry} optimization},
  journal = {Journal of Plasma Physics},
  volume  = {89},
  number  = {2},
  pages   = {955890201},
  year    = {2023},
  doi     = {10.1017/S0022377823000235}
}

@article{holland1977irls,
  author  = {Holland, Paul W. and Welsch, Roy E.},
  title   = {Robust regression using iteratively reweighted least-squares},
  journal = {Communications in Statistics -- Theory and Methods},
  volume  = {6},
  number  = {9},
  pages   = {813--827},
  year    = {1977},
  doi     = {10.1080/03610927708827533}
}

@article{virtanen2020scipy,
  author  = {Virtanen, Pauli and Gommers, Ralf and Oliphant, Travis E. and others},
  title   = {{SciPy} 1.0: fundamental algorithms for scientific computing in {Python}},
  journal = {Nature Methods},
  volume  = {17},
  number  = {3},
  pages   = {261--272},
  year    = {2020},
  doi     = {10.1038/s41592-019-0686-2}
}

@article{conlin2023desc2,
  author  = {Conlin, Rory and Dudt, Daniel W. and Panici, Dario and Kolemen, Egemen},
  title   = {The {DESC} stellarator code suite. {Part} 2. {Perturbation} and continuation methods},
  journal = {Journal of Plasma Physics},
  volume  = {89},
  number  = {3},
  pages   = {955890305},
  year    = {2023},
  doi     = {10.1017/S0022377823000399}
}

@unpublished{gil2026letter,
  author = {Gil, Pedro F. and Kaptanoglu, Alan A.},
  title  = {The ability to build vacuum stellarators is predetermined},
  note   = {Preprint at arXiv (number to be assigned). Submitted to Nature Physics},
  year   = {2026}
}

@misc{gil2026qss,
  author        = {Gil, Pedro F. and Fu, Lanke and Jorge, Rog{\'e}rio and Kaptanoglu, Alan A.},
  title         = {Single-shot single-stage stellarators},
  year          = {2026},
  eprint        = {2611.29090},
  archivePrefix = {arXiv},
  primaryClass  = {physics.plasm-ph}
}

@article{gil2026auglag,
  author  = {Gil, Pedro F. and Li, Weiping and Stratton, Julianne and Kaptanoglu, Alan A. and Stenson, Eve V.},
  title   = {Efficient computation of stellarator coils with an augmented {L}agrangian optimization method},
  journal = {Physical Review E},
  volume  = {114},
  number  = {2},
  pages   = {025202},
  year    = {2026},
  doi     = {10.1103/838f-vbq3}
}

@book{hausdorff1914,
  author    = {Hausdorff, Felix},
  title     = {Grundz{\"u}ge der Mengenlehre},
  publisher = {Veit \& Comp.},
  address   = {Leipzig},
  year      = {1914}
}

@article{huttenlocher1993hausdorff,
  author  = {Huttenlocher, Daniel P. and Klanderman, Gregory A. and Rucklidge, William J.},
  title   = {Comparing images using the {Hausdorff} distance},
  journal = {IEEE Transactions on Pattern Analysis and Machine Intelligence},
  volume  = {15},
  number  = {9},
  pages   = {850--863},
  year    = {1993},
  doi     = {10.1109/34.232073}
}

@book{boyd2004convex,
  author    = {Boyd, Stephen and Vandenberghe, Lieven},
  title     = {Convex Optimization},
  publisher = {Cambridge University Press},
  address   = {Cambridge},
  year      = {2004},
  doi       = {10.1017/CBO9780511804441}
}

@book{golub2013matrix,
  author    = {Golub, Gene H. and Van Loan, Charles F.},
  title     = {Matrix Computations},
  edition   = {4},
  series    = {Johns Hopkins Studies in the Mathematical Sciences},
  publisher = {Johns Hopkins University Press},
  address   = {Baltimore},
  year      = {2013},
  doi       = {10.56021/9781421407944}
}

@inproceedings{shamos1976intersection,
  author    = {Shamos, Michael Ian and Hoey, Dan},
  title     = {Geometric intersection problems},
  booktitle = {17th Annual Symposium on Foundations of Computer Science},
  publisher = {IEEE},
  pages     = {208--215},
  year      = {1976},
  doi       = {10.1109/SFCS.1976.16}
}

@article{hurwitz2024regularized,
  author  = {Hurwitz, Siena and Landreman, Matt and Antonsen, Jr., Thomas M.},
  title   = {Efficient calculation of the self magnetic field, self-force, and self-inductance for electromagnetic coils},
  journal = {IEEE Transactions on Magnetics},
  volume  = {60},
  number  = {11},
  pages   = {1--14},
  year    = {2024},
  doi     = {10.1109/TMAG.2024.3455946}
}

@article{dewar1994qfm,
  author  = {Dewar, R. L. and Hudson, S. R. and Price, P. F.},
  title   = {Almost invariant manifolds for divergence-free fields},
  journal = {Physics Letters A},
  volume  = {194},
  number  = {1--2},
  pages   = {49--56},
  year    = {1994},
  doi     = {10.1016/0375-9601(94)00707-V}
}

@article{najmabadi2008aries,
  author  = {Najmabadi, F. and Raffray, A. R. and {the ARIES-CS Team}},
  title   = {The {ARIES-CS} Compact Stellarator Fusion Power Plant},
  journal = {Fusion Science and Technology},
  volume  = {54},
  number  = {3},
  pages   = {655--672},
  year    = {2008},
  doi     = {10.13182/FST54-655}
}

@article{kappel2024gradient,
  author  = {Kappel, John and Landreman, Matt and Malhotra, Dhairya},
  title   = {The magnetic gradient scale length explains why certain plasmas require close external magnetic coils},
  journal = {Plasma Physics and Controlled Fusion},
  volume  = {66},
  number  = {2},
  pages   = {025018},
  year    = {2024},
  doi     = {10.1088/1361-6587/ad1a3e}
}

@misc{booz_xform,
  author       = {Landreman, Matt},
  title        = {booz\_xform: transformation to {Boozer} coordinates},
  howpublished = {\url{https://github.com/hiddenSymmetries/booz_xform}},
  note         = {Version 0.0.9, accessed November 2026}
}

@article{hurwitz2025forces,
  author  = {Hurwitz, Siena and Landreman, Matt and Huslage, Paul and Kaptanoglu, Alan A.},
  title   = {Electromagnetic coil optimization for reduced {L}orentz forces},
  journal = {Nuclear Fusion},
  volume  = {65},
  number  = {5},
  pages   = {056044},
  year    = {2025},
  doi     = {10.1088/1741-4326/adc9bf}
}

@article{huslage2025strain,
  author  = {Huslage, Paul and Paul, Elizabeth J. and Haque, Mohammed and Gil, Pedro F. and Foppiani, Nicolo and
             Smoniewski, Jason and Stenson, Eve V.},
  title   = {Strain optimisation for {ReBCO} high-temperature superconducting stellarator coils in {SIMSOPT}},
  journal = {Journal of Plasma Physics},
  volume  = {91},
  number  = {2},
  pages   = {E71},
  year    = {2025},
  doi     = {10.1017/S0022377825000224}
}

@inproceedings{cadena2025constellaration,
  author    = {Cadena, Santiago A. and Merlo, Andrea and Laude, Emanuel and Bauer, Alexander and Agrawal, Atul and
               Pascu, Maria and Savtchouk, Marija and Bonauer, Lukas and Guiraud, Enrico and Hudson, Stuart R. and
               Kaiser, Markus},
  title     = {{ConStellaration}: a dataset of {QI}-like stellarator plasma boundaries and optimization benchmarks},
  booktitle = {Advances in Neural Information Processing Systems},
  volume    = {38},
  pages     = {17351--17377},
  year      = {2025},
  doi       = {10.52202/085713-0520}
}

@article{goodman2023qi,
  author  = {Goodman, A. G. and Camacho Mata, K. and Henneberg, S. A. and Jorge, R. and Landreman, M. and Plunk, G. G.
             and Smith, H. M. and Mackenbach, R. J. J. and Beidler, C. D. and Helander, P.},
  title   = {Constructing precisely quasi-isodynamic magnetic fields},
  journal = {Journal of Plasma Physics},
  volume  = {89},
  number  = {5},
  pages   = {905890504},
  year    = {2023},
  doi     = {10.1017/S002237782300065X}
}

@article{wiedman2024qh,
  author  = {Wiedman, Alexander and Buller, Stefan and Landreman, Matt},
  title   = {Coil optimization for quasi-helically symmetric stellarator configurations},
  journal = {Journal of Plasma Physics},
  volume  = {90},
  number  = {3},
  pages   = {905900307},
  year    = {2024},
  doi     = {10.1017/S0022377824000540}
}

@article{neilson2010ncsx,
  author  = {Neilson, G. H. and Gruber, C. O. and Harris, J. H. and Rej, D. J. and Simmons, R. T. and Strykowsky, R. L.},
  title   = {Lessons Learned in Risk Management on {NCSX}},
  journal = {IEEE Transactions on Plasma Science},
  volume  = {38},
  number  = {3},
  pages   = {320--327},
  year    = {2010},
  doi     = {10.1109/TPS.2009.2037889}
}

@article{bosch2013w7x,
  author  = {Bosch, H.-S. and Wolf, R. C. and Andreeva, T. and others},
  title   = {Technical challenges in the construction of the steady-state stellarator {Wendelstein 7-X}},
  journal = {Nuclear Fusion},
  volume  = {53},
  number  = {12},
  pages   = {126001},
  year    = {2013},
  doi     = {10.1088/0029-5515/53/12/126001}
}

@misc{ewers2026coilstellaration,
  author        = {Ewers, Jan-Hendrik and Cadena, Santiago A. and Foppiani, Nicol{\`o} and Merlo, Andrea},
  title         = {{CoilStellaration}: a dataset and benchmark for engineering-aware stellarator coilset generation},
  year          = {2026},
  eprint        = {2611.12689},
  archivePrefix = {arXiv},
  primaryClass  = {cs.LG}
}

@article{nuhrenberg1988qh,
  author  = {N{\"u}hrenberg, J. and Zille, R.},
  title   = {Quasi-helically symmetric toroidal stellarators},
  journal = {Physics Letters A},
  volume  = {129},
  number  = {2},
  pages   = {113--117},
  year    = {1988},
  doi     = {10.1016/0375-9601(88)90080-1}
}

@article{helander2014theory,
  author  = {Helander, Per},
  title   = {Theory of plasma confinement in non-axisymmetric magnetic fields},
  journal = {Reports on Progress in Physics},
  volume  = {77},
  number  = {8},
  pages   = {087001},
  year    = {2014},
  doi     = {10.1088/0034-4885/77/8/087001}
}

@article{gil2026stochastic,
  author  = {Gil, Pedro F. and Smoniewski, Jason and Jorge, Rogerio and Huslage, Paul and Stenson, Eve V.},
  title   = {Stochastic single-stage stellarator optimization using fixed-boundary equilibria},
  journal = {Plasma Physics and Controlled Fusion},
  volume  = {68},
  number  = {10},
  pages   = {105009},
  year    = {2026},
  doi     = {10.1088/1361-6587/aeabd2}
}

@article{spitzer1958,
  author  = {Spitzer, Jr., Lyman},
  title   = {The stellarator concept},
  journal = {Physics of Fluids},
  volume  = {1},
  number  = {4},
  pages   = {253--264},
  year    = {1958},
  doi     = {10.1063/1.1705883}
}

@article{beidler2021w7x,
  author  = {Beidler, C. D. and Smith, H. M. and Alonso, A. and others},
  title   = {Demonstration of reduced neoclassical energy transport in {Wendelstein} 7-{X}},
  journal = {Nature},
  volume  = {596},
  number  = {7871},
  pages   = {221--226},
  year    = {2021},
  doi     = {10.1038/s41586-021-03687-w}
}

@article{fu2025quadcoil,
  author  = {Fu, Lanke and Paul, Elizabeth J. and Kaptanoglu, Alan A. and Bhattacharjee, Amitava},
  title   = {Global stellarator coil optimization with quadratic constraints and objectives},
  journal = {Nuclear Fusion},
  volume  = {65},
  number  = {2},
  pages   = {026045},
  year    = {2025},
  doi     = {10.1088/1741-4326/ada810}
}

@article{strickler2002coilopt,
  author  = {Strickler, Dennis J. and Berry, Lee A. and Hirshman, Steven P.},
  title   = {Designing coils for compact stellarators},
  journal = {Fusion Science and Technology},
  volume  = {41},
  number  = {2},
  pages   = {107--115},
  year    = {2002},
  doi     = {10.13182/FST02-A206}
}

@article{mcgreivy2021focusadd,
  author  = {McGreivy, Nick and Hudson, Stuart R. and Zhu, Caoxiang},
  title   = {Optimized finite-build stellarator coils using automatic differentiation},
  journal = {Nuclear Fusion},
  volume  = {61},
  number  = {2},
  pages   = {026020},
  year    = {2021},
  doi     = {10.1088/1741-4326/abcd76}
}

@article{trefethen2014trapezoidal,
  author  = {Trefethen, Lloyd N. and Weideman, J. A. C.},
  title   = {The exponentially convergent trapezoidal rule},
  journal = {SIAM Review},
  volume  = {56},
  number  = {3},
  pages   = {385--458},
  year    = {2014},
  doi     = {10.1137/130932132}
}

@article{zhu2018newton,
  author  = {Zhu, Caoxiang and Hudson, Stuart R. and Song, Yuntao and Wan, Yuanxi},
  title   = {Designing stellarator coils by a modified {Newton} method using {FOCUS}},
  journal = {Plasma Physics and Controlled Fusion},
  volume  = {60},
  number  = {6},
  pages   = {065008},
  year    = {2018},
  doi     = {10.1088/1361-6587/aab8c2}
}

@misc{montoison2025gpu,
  author = {Montoison, Alexis and Pacaud, Fran{\c{c}}ois and Shin, Sungho and Anitescu, Mihai},
  title  = {{GPU} implementation of second-order linear and nonlinear programming solvers},
  year   = {2025},
  note   = {Preprint at \url{https://arxiv.org/abs/2508.16094}}
}

@article{fu2025coilproxy,
  author  = {Fu, Lanke and Panici, Dario and Paul, Elizabeth J. and Kaptanoglu, Alan A. and Bhattacharjee, Amitava},
  title   = {A flexible and differentiable coil proxy for stellarator equilibrium optimization},
  journal = {Physics of Plasmas},
  volume  = {33},
  number  = {6},
  pages   = {062506},
  year    = {2026},
  doi     = {10.1063/5.0307710}
}

@article{jang2026ess,
  author  = {Jang, Byoungchan and Landreman, Matt and Conlin, Rory},
  title   = {Exponential spectral scaling: robust and efficient stellarator boundary optimisation via mode-dependent scaling},
  journal = {Journal of Plasma Physics},
  volume  = {92},
  number  = {1},
  pages   = {E15},
  year    = {2026},
  doi     = {10.1017/S0022377825101074}
}

\end{document}